\documentclass[a4paper,11pt]{article}
\usepackage{jheppub}
\usepackage{amsmath,amssymb,bm,graphicx,booktabs,array,xcolor}
\let\OriginalTableOfContents\tableofcontents
\renewcommand{\tableofcontents}{\begingroup\small\OriginalTableOfContents\endgroup}
\usepackage{xcolor}
\usepackage[normalem]{ulem}

\newcommand{\dd}{\mathrm{d}}
\newcommand{\ii}{i}
\newcommand{\tr}{\operatorname{tr}}
\newcommand{\as}{a_s}
\newcommand{\Sex}{\bm{S}^{\mathrm{ex}}}
\newcommand{\Sone}{\bm{S}^{\mathrm{1d}}}
\newcommand{\Stwo}{\bm{S}^{\mathrm{2d}}}

\DeclareMathOperator*{\SumInt}{
\mathchoice
  {\ooalign{$\displaystyle\sum$\cr\hidewidth$\displaystyle\int$\hidewidth\cr}}
  {\ooalign{\raisebox{.14\height}{\scalebox{.7}{$\textstyle\sum$}}\cr\hidewidth$\textstyle\int$\hidewidth\cr}}
  {\ooalign{\raisebox{.2\height}{\scalebox{.6}{$\scriptstyle\sum$}}\cr$\scriptstyle\int$\cr}}
  {\ooalign{\raisebox{.2\height}{\scalebox{.6}{$\scriptstyle\sum$}}\cr$\scriptstyle\int$\cr}}
}


\title{\boldmath{} NNLO fully differential and TMD soft functions for $pp\to$ dijet production}

\author[a]{Rong-Jun Fu,}
\author[b]{Ze Long Liu,}
\author[a,c,d,e]{Ding Yu Shao}
\author[a]{and Yu Xuan Sun}

\affiliation[a]{Department of Physics, Center for Field Theory and Particle Physics, and Key Laboratory of Nuclear Physics and Ion-beam Application (MOE), Fudan University, Shanghai, 200433, China}
\affiliation[b]{Theoretical Physics Division, Institute of High Energy Physics, Chinese Academy of Sciences, Beijing 100049, China}

\affiliation[c]{Shanghai Research Center for Theoretical Nuclear Physics, NSFC and Fudan University, Shanghai 200438, China}
\affiliation[d]{Center for High Energy Physics, Peking University, Beijing 100871, China}
\affiliation[e]{South China Center for Theoretical Particle and Nuclear Physics, NSFC, Southern Center for Nuclear-Science Theory (SCNT), Institute of Modern Physics, Chinese Academy of Sciences, Huizhou 516000, China}

\emailAdd{rjfu23@m.fudan.edu.cn}
\emailAdd{liuzelong@ihep.ac.cn}
\emailAdd{dyshao@fudan.edu.cn}
\emailAdd{yxsun24@m.fudan.edu.cn}

\abstract{
We calculate the global soft functions for dijet production in proton-proton collisions up to next-to-next-to-leading order (NNLO) in QCD.
The fully differential and the transverse-momentum-dependent (TMD) soft functions are obtained from the same correlator of two incoming and two outgoing lightlike Wilson lines.
At two loops, using reverse unitarity, integration-by-parts reduction and canonical differential equations, we reproduce the known fully differential color-dipole contribution and obtain the color-tripole contribution for the first time. The two-loop TMD soft functions are then obtained by using the exponential rapidity regulator.
For the two-dimensional measurement, the tripole contributions involving both outgoing Wilson lines give rise to a finite azimuthal dependence.
The summed tripole contribution reduces to the one-dimensional result when the impact parameter is normal to the Born scattering plane. We demonstrate the validity of the TMD soft function by checking its consistency with the renormalization-group (RG) and rapidity RG equations up to NNLO.
Our results provide the NNLO global soft functions required for dijet transverse-momentum resummation and $q_T$ slicing.
}

\begin{document}
\maketitle
\flushbottom

\section{Introduction}
\label{sec:introduction}

Dijet azimuthal decorrelation and transverse-momentum imbalance probe soft and collinear radiation in quantum chromodynamics (QCD) at hadron colliders.
At the Born level, the two jets are back-to-back in the transverse plane, while additional radiation generates a nonzero azimuthal decorrelation $\delta\phi$ and transverse-momentum imbalance $\bm q_T$.
In the back-to-back limit, fixed-order predictions contain large logarithms of $\delta\phi$ or $q_T/p_T$, which need to be resummed to all orders in the QCD strong coupling.
Soft-collinear effective theory (SCET) provides a systematic framework for separating the hard scattering from collinear and soft radiation at leading power~\cite{Bauer:2000ew,Bauer:2000yr,Bauer:2001ct,Bauer:2001yt,Bauer:2002nz,Beneke:2002ph}.
For dijet production, transverse-momentum-dependent (TMD) factorization formulas depend on the measured observable and the jet definition~\cite{Banfi:2008qs,Fu:2026nkd}.
At leading power, azimuthal decorrelation is related to the momentum component normal to the Born scattering plane, whereas the transverse-momentum imbalance involves both components in the transverse plane.

These factorization formulas provide the basis for slicing (non-local subtraction) and resummation.
Their fixed-order expansion determines the leading-power contribution from unresolved radiation below the slicing cut, while renormalization group (RG) and rapidity renormalization group (RRG) evolution resum the large logarithms~\cite{Chiu:2011qc,Chiu:2012ir}.
For processes with jets, slicing can be based on $N$-jettiness~\cite{Stewart:2010tn,Boughezal:2015dva,Gaunt:2015pea}, whose soft function has been studied at two and three loops~\cite{Bell:2023yso,Agarwal:2024gws,Buonocore:2026yai,Agarwal:2026dnj,Baranowski:2024vxg,Buonocore:2026tsu,Buonocore:2026eav}, or on $k_T^{\mathrm{ness}}$ and its variants~\cite{Buonocore:2022mle,Buonocore:2023rdw,Haag:2025dissecting,Buonocore:2025ysd,Buonocore:2025ucn}.
The $q_T$ slicing method, originally developed for color-singlet production~\cite{Catani:2007vq}, was extended to multijet final states in ref.~\cite{Fu:2024fgj} using recoil-free winner-take-all (WTA) jet axes~\cite{Salam:WTAUnpublished,Bertolini:2013iqa}.
The WTA axes are insensitive to soft recoil~\cite{Neill:2016vbi} and have also been used for boson-jet correlations~\cite{Chien:2020hzh,Chien:2022wiq} and lepton-jet observables~\cite{Fang:2023thw,Fang:2024auf}.
Related slicing methods using WTA jet axes have been applied to hadron production in deep-inelastic scattering (DIS) at finite transverse momentum~\cite{Dong:2026eas} and to unpolarized and polarized semi-inclusive DIS~\cite{Dong:2026uvw,Dong:2026eho}.
Resummed predictions for dijet azimuthal decorrelation and transverse-momentum imbalance at the LHC were obtained in ref.~\cite{Fu:2026nkd}.
For the transverse-momentum imbalance, the small-jet-radius factorization further separates contributions from radiation near jet boundaries, which can introduce additional soft modes~\cite{Chien:2015cka} and non-global evolution~\cite{Dasgupta:2001sh,Becher:2015hka,Becher:2016mmh,Larkoski:2015zka,Caron-Huot:2015bja,Becher:2016omr}.

The global soft function in these factorization formulas describes wide-angle soft radiation from the incoming and outgoing hard partons.
For dijet production, it is a matrix in color space built from two incoming and two outgoing lightlike soft Wilson lines.
In the small-jet-radius and back-to-back limits specified below, it is common to the WTA and standard-jet factorization formulas, while the jet and boundary-sensitive soft functions differ.
For two back-to-back lightlike Wilson lines, the TMD soft function has been calculated up to two loops by using the modified $\delta$ regulator~\cite{Echevarria:2015byo} and the $\eta$ regulator~\cite{Luebbert:2016itl}.
The corresponding fully differential soft function has been obtained up to three loops~\cite{Li:2011zp,Li:2016axz,Li:2016ctv}.
One-dimensional TMD soft functions involving multiple Wilson lines have been studied for the back-to-back transverse energy-energy correlator~\cite{Gao:2019ojf,Gao:2023ivm}, including the connected two-loop tripole contribution for dijet production~\cite{Gao:2023ivm}.
For the full transverse-momentum imbalance, the dijet global soft function is known at next-to-leading order (NLO)~\cite{Fu:2026nkd}.
Extending this result to next-to-next-to-leading order (NNLO) requires a calculation of the azimuthal dependence of the soft function.
For the one-dimensional measurement, the spatial impact parameter is normal to the Born scattering plane and hence orthogonal to all four hard directions.
For the two-dimensional measurement, it remains transverse to the beams but generally has nonzero projections along the jet directions.
The resulting finite angular terms cannot be inferred from the one-dimensional soft function or from its RG evolution.

In this paper, we calculate the global soft function for $pp\to$ dijet production up to NNLO for three measurements: fully differential (exclusive), one-dimensional TMD, and two-dimensional TMD.
We use reverse unitarity~\cite{Anastasiou:2002yz} to express phase-space integrals as cut loop integrals, reduce them using integration-by-parts (IBP) identities~\cite{Tkachov:1981wb,Chetyrkin:1981qh,Laporta:2000dsw}, and solve canonical differential equations for the master integrals~\cite{Kotikov:1990kg,Remiddi:1997ny,Gehrmann:1999as,Henn:2013pwa}.
Related methods have recently been used to obtain fully differential soft functions with heavy-quark lines~\cite{Liu:2024hfa,Liu:2025soft}.
We reproduce the known exclusive dipole result~\cite{Li:2011zp} and use its coefficient functions, collected in appendix~\ref{app:dipoles-2d}, to obtain the dipole contributions for both TMD measurements.
The exclusive tripole is expressed in terms of Goncharov polylogarithms (GPLs) for timelike measurements, while the TMD tripoles are calculated directly in TMD kinematics using the exponential rapidity regulator~\cite{Li:2016axz}.
Both the dipole and tripole contributions to the two-dimensional TMD soft function depend on the azimuthal angle.
In particular, the tripoles involving one incoming and two outgoing Wilson lines contain finite, azimuth-dependent dilogarithmic terms.
We also renormalize the two-dimensional soft function and derive its evolution with respect to the renormalization and rapidity scales up to NNLO.
These results provide the two-loop global soft functions required for dijet transverse-momentum resummation and WTA-based $q_T$ slicing.

The paper is organized as follows.
Section~\ref{sec:definitions} presents the factorization formulas and defines the soft functions, and section~\ref{sec:calculation} describes their calculation.
Section~\ref{sec:two-loop-results} presents the dipole and tripole contributions and the full soft functions up to NNLO.
Section~\ref{sec:renormalization-2d} derives the two-dimensional TMD renormalization and evolution, and section~\ref{sec:conclusions} concludes.
The appendices present dipole coefficients up to NNLO (appendix~\ref{app:dipoles-2d}), one-dimensional renormalization (appendix~\ref{app:renormalization-1d}) and anomalous dimensions (appendix~\ref{app:anomalous-dimensions}).

\section{Factorization theorems and soft functions}%
\label{sec:definitions}

\subsection{Born kinematics}%
\label{sec:born-kinematics}

We study inclusive dijet production in hadron collisions,
\begin{equation}
 p(P_1)+p(P_2)\to J(p_{3})+J(p_{4})+X,
\end{equation}
where $p(P_{1,2})$ are the incoming protons, $J(p_{3,4})$ denote the two leading jets, and $X$ represents the unobserved hadronic final state.

At the Born level, the underlying hard process is a $2\to2$ scattering of massless partons.
We work in the proton-proton center-of-mass frame, which we refer to as the hadronic or laboratory frame.
Working in the massless approximation, we align the beam axis with the lightlike vectors
\begin{equation}
 n_1^\mu=(1,0,0,1),\qquad n_2^\mu=(1,0,0,-1),
\end{equation}
such that the incoming proton and parton momenta are given by
\begin{align}
 P_1^\mu&=\frac{\sqrt{s}}{2}n_1^\mu,
 &P_2^\mu&=\frac{\sqrt{s}}{2}n_2^\mu,\nonumber\\
 p_1^\mu&=\xi_1P_1^\mu=\frac{\xi_1\sqrt{s}}{2}n_1^\mu,
 &p_2^\mu&=\xi_2P_2^\mu=\frac{\xi_2\sqrt{s}}{2}n_2^\mu .
 \label{eq:hadronic-incoming-momenta}
\end{align}
Here $\sqrt{s}$ is the hadronic center-of-mass energy and $\xi_1,\xi_2$ are the incoming parton momentum fractions.
In this frame, the outgoing parton momenta are characterized by a common transverse-momentum magnitude $p_T$ and rapidities $\eta_3,\eta_4$.
Choosing the scattering plane as the $x$-$z$ plane, we write
\begin{align}
 p_3^\mu=p_T(\cosh\eta_3,1,0,\sinh\eta_3), \qquad
 p_4^\mu=p_T(\cosh\eta_4,-1,0,\sinh\eta_4),
 \label{eq:hadronic-outgoing-momenta}
\end{align}
where momentum conservation yields
\begin{equation}
 \xi_1=\frac{p_T}{\sqrt{s}}(e^{\eta_3}+e^{\eta_4}),\qquad
 \xi_2=\frac{p_T}{\sqrt{s}}(e^{-\eta_3}+e^{-\eta_4}).
 \label{eq:born-momentum-fractions}
\end{equation}

To facilitate the tripole calculation detailed in section~\ref{sec:calculation}, we introduce the partonic center-of-mass frame, defined as the rest frame of the two incoming partons. 
Boosting the hadronic-frame momenta along the beam axis by rapidity $-(\eta_3+\eta_4)/2$, we obtain
\begin{align}
 p_1^{\prime\mu}=\frac{\sqrt{\hat s}}{2}n_1^\mu,&\quad
 p_2^{\prime\mu}=\frac{\sqrt{\hat s}}{2}n_2^\mu,\nonumber\\
 p_3^{\prime\mu}=\frac{\sqrt{\hat s}}{2}
 (1,\sin\theta,0,\cos\theta)&,\quad
 p_4^{\prime\mu}=\frac{\sqrt{\hat s}}{2}
 (1,-\sin\theta,0,-\cos\theta),
 \label{eq:partonic-com-momenta}
\end{align}
where $\theta$ denotes the polar angle between parton~3 and the beam axis.
In terms of the rapidity difference $\Delta\eta=\eta_3-\eta_4$, we have
\begin{equation}
 \begin{aligned}
 \hat s&={(p_1+p_2)}^2=\xi_1\xi_2s,
 &\frac{\sqrt{\hat s}}{2}&=p_T\cosh\!\left(\frac{\Delta\eta}{2}\right),\\
 \sin\theta&=\operatorname{sech}\!\left(\frac{\Delta\eta}{2}\right),
 &\cos\theta&=\tanh\!\left(\frac{\Delta\eta}{2}\right).
 \end{aligned}
 \label{eq:partonic-com-relations}
\end{equation}

\subsection{One-dimensional TMD factorization}%
\label{sec:one-dimensional-factorization}

The final-state jets are defined using the anti-$k_t$ clustering algorithm~\cite{Cacciari:2008gp} with either WTA or standard E-scheme recombination.
Beyond the Born approximation, initial- and final-state radiation causes the jets to deviate from exact azimuthal back-to-back alignment, quantified by the azimuthal decorrelation
\begin{align}
      \delta\phi = |\pi - |\phi_3 - \phi_4||.
\end{align}
Furthermore, we define the dijet transverse-momentum imbalance $\bm q_T$ as the vector sum of the transverse momenta of the leading two jets,
\begin{align}
      \bm q_T = \bm p_{3,T}+\bm p_{4,T},
\end{align} 
where boldface symbols denote two-dimensional vectors in the transverse plane. 
For a planar Born configuration with jets in the $x$-$z$ plane, azimuthal decorrelation in the back-to-back limit corresponds to a transverse-momentum component perpendicular to the scattering plane, 
\begin{align}
      \delta\phi \approx \frac{|q_y|}{p_T}.
\end{align}
Measuring this out-of-plane component $q_y$ allows us to study collinear and soft emissions within a relatively simple one-dimensional TMD factorization framework.

In the back-to-back limit $|q_y|\ll p_T$, the differential cross section for $q_y$ defined with recoil-free WTA jet axes takes the factorized form~\cite{Fu:2024fgj,Fu:2026nkd}
\begin{align}
 \frac{\dd\sigma^{\rm WTA}}{\dd\Phi_B\,\dd q_y}
 ={}&\sum_{ijk\ell}\frac{\xi_1\xi_2}{16\pi\hat s^2}\frac{2p_T}{1+\delta_{k\ell}}
 \int_{-\infty}^{\infty}\frac{\dd b_y}{2\pi}
 e^{\ii b_{y}q_y} B_{i/p}(\xi_1,b_y,\omega_1,\mu,\nu)
 B_{j/p}(\xi_2,b_y,\omega_2,\mu,\nu)
 \nonumber\\
  &\times\tr\!\left[\bm H_{ij\to k\ell}(p_T,\eta_3-\eta_4,\mu)
             \Sone_{ij\to k\ell}(b_y,\eta_3,\eta_4,\mu,\nu)\right] \nonumber\\
 &\times\mathcal J^{\rm WTA}_{k}(b_y,\omega_3,\mu,\nu)
       \mathcal J^{\rm WTA}_{\ell}(b_y,\omega_4,\mu,\nu),
 \label{eq:one-dimensional-factorization}
\end{align}
where the sum runs over the partonic channels $i(p_1)+j(p_2)\to k(p_3)+\ell(p_4)$, with $i,j,k,\ell$ labeling the parton flavors.
We employ the Born phase-space measure $\dd\Phi_B\equiv\dd p_T\,\dd\eta_3\,\dd\eta_4$.
The transverse momentum $p_T$ and rapidity difference $\Delta\eta=\eta_3-\eta_4$ determine the partonic Mandelstam invariants and hence the kinematic dependence of the hard function $\bm H_{ij\to k\ell}$.
The soft function $\Sone_{ij\to k\ell}$ depends on $\eta_3,\eta_4$ through the Wilson-line directions, while the fixed jet azimuths $\phi_3=0$ and $\phi_4=\pi$ are suppressed in its arguments.
The hard and soft functions are matrices in color space, and the trace is taken over color indices.
The light-cone energies entering the beam and jet functions are $\omega_r=\bar{n}_r\cdot p_r=2E_r$ for $r=1,\ldots,4$, where $E_r$ is the energy of Born parton $r$ in the hadronic frame.

The hard, beam and jet functions entering eq.~\eqref{eq:one-dimensional-factorization} are available in the literature.
The hard functions for massless $2\to2$ QCD scattering are known at NLO~\cite{Kelley:2010fn} and NNLO~\cite{Broggio:2014hoa}.
They can be constructed from helicity amplitudes~\cite{Moult:2015aoa}, which are now known through three loops~\cite{caolaThreeloopHelicityAmplitudes2021,Caola:2021izf,Caola:2022dfa}.
The TMD beam-function matching coefficients are known at NNLO~\cite{Gehrmann:2012ze,Gehrmann:2014yya,Luebbert:2016itl,Echevarria:2016scs,Luo:2019hmp,Luo:2019bmw} and, for unpolarized quarks and gluons, at N$^3$LO~\cite{Ebert:2020yqt,luoUnpolarizedQuarkGluon2021}.
In the limit $|q_y|/p_T\ll R\ll1$, the WTA jet functions of refs.~\cite{Gutierrez-Reyes:2018qez,Gutierrez-Reyes:2019vbx} are independent of the jet radius $R$ at leading power.
Their use in one-dimensional TMD factorization is discussed in refs.~\cite{Chien:2020hzh,Chien:2022wiq,Fu:2026nkd}.

For standard jets with E-scheme recombination, $p_{r}^{\mu}=\sum_{k\in J_r}p_k^{\mu}$, the jet axis aligns with the total three-momentum of the clustered constituents, and $q_y=p_{3,y}+p_{4,y}$ receives recoil contributions only from radiation outside the two jets.
This separation between in-jet and out-of-jet radiation generates non-global logarithms (NGLs)~\cite{Banfi:2008qs,Dasgupta:2001sh,Chien:2022wiq}.
Within the multi-Wilson-line factorization framework~\cite{Becher:2015hka,Becher:2016mmh,Becher:2016omr,Chien:2019gyf}, we write the dijet factorization formula of ref.~\cite{Gao:2023ulg} with its multiplicity dependence made explicit.
As in refs.~\cite{Gao:2023ulg,Kang:2020xez}, the standard-jet factorization formulas neglect possible factorization-breaking contributions from Glauber exchange.
In the back-to-back limit $|q_y|\ll p_T R$ with $R\ll1$, the factorized cross section reads
\begin{align}
 \frac{\dd\sigma^{\rm std}}{\dd\Phi_B\,\dd q_y}
 ={}&\sum_{ijk\ell}\frac{\xi_1\xi_2}{16\pi\hat s^2}\frac{2p_T}{1+\delta_{k\ell}}
 \int_{-\infty}^{\infty}\frac{\dd b_y}{2\pi}
 e^{\ii b_y q_y} B_{i/p}(\xi_1,b_y,\omega_1,\mu,\nu)
 B_{j/p}(\xi_2,b_y,\omega_2,\mu,\nu)\nonumber\\
 &\times\tr\!\left[\bm H_{ij\to k\ell}(p_T,\eta_3-\eta_4,\mu)
                    \Sone_{ij\to k\ell}(b_y,\eta_3,\eta_4,\mu,\nu)\right]\nonumber\\
 &\times\prod_{r=3,4}\biggl[\sum_{m=1}^{\infty}
 \left\langle\bm{\mathcal J}_{f_r,m}(\{\underline{n_r}\},p_T R,\mu)
 \otimes\bm{\mathcal U}^{\rm 1d}_{f_r,m}(\{\underline{n_r}\},b_y,R,\mu,\nu)
 \right\rangle\biggr],
 \label{eq:one-dimensional-standard-factorization}
\end{align}
where the hard, beam and global soft functions are identical to those in eq.~\eqref{eq:one-dimensional-factorization}.
Here $f_3=k$ and $f_4=\ell$ label the final-state parton flavors.
The jet and collinear-soft (``coft'') functions, $\bm{\mathcal J}_{f_r,m}$ and $\bm{\mathcal U}^{\rm 1d}_{f_r,m}$, are defined in color and multiplicity space, with $m$ counting the energetic collinear partons in jet $r$~\cite{Becher:2015hka,Chien:2019gyf}.
The symbol $\otimes$ denotes angular integration over their lightlike directions $\{\underline{n_r}\}=\{n_{ra}\}_{a=1}^m$, and $\langle\cdots\rangle$ denotes the normalized color trace.

The relevant final-state collinear and coft modes scale as~\cite{Gao:2023ulg}
\begin{equation}
 p_{{\rm c},r}^{\mu}\sim p_T{(R^2,1,R)}_{n_r\bar n_r},\qquad
 p_{{\rm cs},r}^{\mu}\sim\frac{|q_y|}{R}{(R^2,1,R)}_{n_r\bar n_r},
 \label{eq:standard-1d-modes}
\end{equation}
in light-cone coordinates $(n_r\cdot p,\bar n_r\cdot p,p_{\perp r})$.
The coft and global soft modes have the same characteristic virtuality $q_y^2$ but are separated in rapidity, corresponding to an SCET$_{\mathrm{II}}$ hierarchy that requires introducing the rapidity scale $\nu$ in $\bm{\mathcal U}^{\rm 1d}_{f_r,m}$~\cite{Chiu:2011qc,Chiu:2012ir}.

\subsection{Two-dimensional TMD factorization}%
\label{sec:two-dimensional-factorization}

When the measurement is extended to the full transverse momentum imbalance $\bm q_T$, the soft function also depends on $\phi_b$, the azimuthal angle of the Fourier-conjugate vector $\bm b_T$, defined relative to the direction of $\bm p_{3,T}$ (chosen as the $x$ axis).
For WTA jet axes, the leading-power factorization in the back-to-back regime and small $R$ limit $q_T\ll p_T R\ll p_T$ reads~\cite{Fu:2026nkd}
\begin{align}
 \frac{\dd\sigma^{\rm WTA}}{\dd\Phi_B\,\dd^2\bm q_T}
 ={}&\sum_{ijk\ell}\frac{\xi_1\xi_2}{16\pi\hat s^2}\frac{2p_T}{1+\delta_{k\ell}}
 \int\frac{\dd^2\bm b_T}{{(2\pi)}^2}
 e^{\ii\bm b_T\cdot\bm q_T} B_{i/p}(\xi_1,b_T,\omega_1,\mu,\nu)
 B_{j/p}(\xi_2,b_T,\omega_2,\mu,\nu)
 \nonumber\\
  &\times\tr\!\left[\bm H_{ij\to k\ell}(p_T,\eta_3-\eta_4,\mu)
             \Stwo_{ij\to k\ell}(b_T,\phi_b,\eta_3,\eta_4,\mu,\nu)\right]\nonumber\\
 &\times\prod_{r=3,4}\left[
       \mathcal J^{\rm WTA}_{f_r}(b_y,\omega_r,\mu,\nu)\,
       \mathcal S^{\rm bnd,WTA}_{f_r}(\bm b_T,\eta_r,R,\mu,\nu)
       \right].
 \label{eq:two-dimensional-factorization}
\end{align}
Here $b_y=b_T\sin\phi_b$ is the impact-parameter component normal to the Born scattering plane.
As in eq.~\eqref{eq:one-dimensional-factorization}, the WTA jet functions depend only on $b_y$.
The beam functions depend on $b_T$, while the global and jet-boundary soft functions also depend on $\phi_b$.
The $\mathcal S^{\rm bnd,WTA}_{f_r}$ functions arise from the small-$R$ refactorization of the WTA $q_T$ soft function.\footnote{In the small-$R$ limit, each WTA jet-boundary soft function can be further refactorized into collinear-soft and ultra-collinear-soft functions in multiplicity space~\cite{Fu:2026nkd}.
Here the multiplicity counts resolved collinear-soft emissions inside the jet.
These functions should be distinguished from the standard-jet coft functions $\bm{\mathcal U}_{f_r,m}$, where $m$ counts energetic collinear partons in the jet.}
The global soft and hard functions are matrices in color space, whereas the beam, WTA jet and jet-boundary soft functions are color diagonal.

For standard jets, the two-dimensional analog of eq.~\eqref{eq:one-dimensional-standard-factorization} involves the same jet functions $\bm{\mathcal J}_{f_r,m}$ but a different coft operator $\bm{\mathcal U}^{\rm 2d}_{f_r,m}$.
In the back-to-back regime $q_T\ll p_T R$ with $R\ll1$~\cite{Kang:2020xez,Chien:2019gyf},
\begin{align}
 \frac{\dd\sigma^{\rm std}}{\dd\Phi_B\,\dd^2\bm q_T}
 ={}&\sum_{ijk\ell}\frac{\xi_1\xi_2}{16\pi\hat s^2}\frac{2p_T}{1+\delta_{k\ell}}
 \int\frac{\dd^2\bm b_T}{{(2\pi)}^2}
 e^{\ii\bm b_T\cdot\bm q_T} B_{i/p}(\xi_1,b_T,\omega_1,\mu,\nu)
 B_{j/p}(\xi_2,b_T,\omega_2,\mu,\nu)\nonumber\\
 &\times\tr\!\left[\bm H_{ij\to k\ell}(p_T,\eta_3-\eta_4,\mu)
             \Stwo_{ij\to k\ell}(b_T,\phi_b,\eta_3,\eta_4,\mu,\nu)\right] \nonumber\\
 &\times\prod_{r=3,4}\biggl[\sum_{m=1}^{\infty}
 \left\langle\bm{\mathcal J}_{f_r,m}(\{\underline{n_r}\},p_T R,\mu)
 \otimes\bm{\mathcal U}^{\rm 2d}_{f_r,m}(\{\underline{n_r}\},\bm b_T,R,\mu)
 \right\rangle\biggr].
 \label{eq:two-dimensional-standard-factorization}
\end{align}
For the two-dimensional measurement, the coft momentum scales as
\begin{equation}
 p_{{\rm cs},r}^{\mu}\sim q_T{(R^2,1,R)}_{n_r\bar n_r}.
 \label{eq:standard-2d-mode}
\end{equation}
Its characteristic virtuality $q_T^2R^2$ is below the global soft virtuality $q_T^2$, giving an SCET$_{\mathrm{I}}$ hierarchy in which the coft function carries no independent rapidity scale~\cite{Chien:2019gyf,Kang:2020xez}.
The jet and coft products in ref.~\cite{Kang:2020xez} are organized into the multiplicity sums required for non-global evolution~\cite{Becher:2016mmh,Chien:2019gyf,Balsiger:2018ezi}.

Wide-angle soft radiation at scales $q_T$ or $|q_y|$ is sensitive only to the total color charge of each jet and not to the details of the jet recombination scheme.
Consequently, at leading power in the small-$R$ expansion, the global soft functions $\Sone$ and $\Stwo$ are identical for WTA and standard jet axes.
The NNLO global soft functions computed in this paper therefore serve as common ingredients for both families of factorization formulas above.

\subsection{Definition of the global soft functions}%
\label{sec:conventions}

All global soft functions in the factorization formulas above derive from a single correlator of four soft Wilson lines.
For lightlike directions $n_i\parallel p_i$, we define the Wilson-line operator in color space
\begin{equation}
  \bm O_s(x)=\bm S_{n_1}(x)\bm S_{n_2}(x)\bm S_{n_3}(x)\bm S_{n_4}(x),
\end{equation}
where the path ordering and the integration range of each Wilson line depend on whether the associated parton is incoming or outgoing.

The position-space soft function is defined by
\begin{equation}
 \bm S(b;\{n_i\})=
\SumInt_X
 \langle 0|\overline{\bm T}\,[\bm O_s^\dagger(b)]|X\rangle
 \langle X|\bm T\,[\bm O_s(0)]|0\rangle .
 \label{eq:master-soft}
\end{equation}
Here $\bm T$ and $\overline{\bm T}$ denote time and anti-time ordering, respectively, and $\SumInt_X$ denotes the sum over soft final states, including the integration over their phase space.
Translation invariance implies
\begin{equation}
 \langle0|\overline{\bm T}[\bm O_s^\dagger(b)]|X\rangle
 =e^{-\ii k\cdot b}
 \langle0|\overline{\bm T}[\bm O_s^\dagger(0)]|X\rangle,
\end{equation}
where $k$ is the total four-momentum of the soft state $|X\rangle$.
The separation $b^\mu$ is therefore Fourier conjugate to the total soft momentum.

The fully differential (or exclusive) soft function $\Sex$ is evaluated for a generic timelike separation $b^\mu$, while the TMD measurements restrict its spatial part to the transverse plane.
The three configurations are
\begin{equation} \label{eq:three-projections}
\begin{aligned}
 \Sex: &\ \hbox{generic timelike } b^\mu,\quad \\
 \Sone:&\ \bm b_T=(0,b_y),\quad \\
 \Stwo:&\ \bm b_T=b_T(\cos\phi_b,\sin\phi_b).
\end{aligned}
\end{equation}

To regulate rapidity divergences in the TMD soft functions $\Sone$ and $\Stwo$, we adopt the exponential rapidity regulator~\cite{Li:2016axz} and analytically continue the temporal component of $b^\mu$ to negative imaginary values,
\begin{equation}
 b^\mu=\left(-\ii\frac{b_0}{\nu},\,\bm b_T,\,0\right)
      =-\ii b_T\left(\alpha,\,\ii\widehat{\bm b}_T,\,0\right),
 \qquad
 \alpha=\frac{b_0}{b_T\nu}>0,
 \label{eq:rapidity-regulator}
\end{equation}
where $b_0=2e^{-\gamma_E}$, $b_T=|\bm b_T|$ and $\widehat{\bm b}_T=\bm b_T/b_T$.
The Fourier weight then becomes
\begin{equation}
 e^{-\ii k\cdot b}
 =\exp\!\left[-\frac{b_0k^0}{\nu}+\ii\bm k_T\cdot\bm b_T\right].
\end{equation}
The TMD soft functions are given by the leading-power expansion as $\alpha\to0^+$, which retains the rapidity logarithms and terms independent of $\alpha$.
We use the same rapidity regulator for the one- and two-dimensional TMD measurements.

\section{Calculation of the global soft function}%
\label{sec:calculation}

We perform the calculation in dimensional regularization with $d=4-2\epsilon$ and renormalize the soft function in the $\overline{\mathrm{MS}}$ scheme.
The perturbative expansions of the bare and renormalized soft functions read
\begin{align}
 \bm S_{\rm bare}
 &=\bm1+\as Z_\alpha\bm S_{\rm bare}^{(1)}
   +(\as Z_\alpha)^2\bm S_{\rm bare}^{(2)}+\mathcal O(\as^3),\nonumber\\
 \bm S&=\bm1+\as\bm S^{(1)}+\as^2\bm S^{(2)}+\mathcal O(\as^3)\,,
 \label{eq:bare-expansion}
\end{align}
where $\as\equiv\alpha_s(\mu)/(4\pi)$ is the renormalized QCD coupling and $Z_\alpha=1- \as\beta_0/\epsilon +\mathcal O(\as^2)$ is the coupling renormalization factor, with $\beta_0$ given in appendix~\ref{app:anomalous-dimensions}.

Non-Abelian exponentiation~\cite{Gatheral:1983cz,Frenkel:1984pz,Mitov:2010rp,Gardi:2013ita} implies that only connected color factors appear in the exponent of the soft function.
Up to two loops, we have
\begin{equation}
 \bm S=\exp\!\left[
 \bm S_{\rm dip}+\as^2\bm S_{\rm tri}^{(2)}
 +\mathcal O(\as^3)
 \right].
 \label{eq:web-decomposition}
\end{equation}
Here $\bm S_{\rm dip}$ collects the connected dipole contributions, proportional to $\mathbf{T}_i\!\cdot\!\mathbf{T}_j$, while $\bm S_{\rm tri}^{(2)}$ is the two-loop tripole coefficient, proportional to $i f^{abc}\mathbf{T}_i^a\mathbf{T}_j^b\mathbf{T}_k^c$.
The operators $\mathbf{T}_i$ denote the color generators of the hard partons~\cite{Catani:1996vz}.
The double-real contribution to the soft function contains only dipole terms and products of one-loop dipoles, with the latter generated by exponentiation~\cite{Catani:1999ss}.
The connected tripole therefore receives only real-virtual contributions at this order.

To evaluate the dipole and tripole contributions, we follow ref.~\cite{Liu:2025soft} and introduce the momentum-space representation of the bare soft function defined in eq.~\eqref{eq:master-soft},
\begin{equation}
 \begin{aligned}
  \bm S_{\rm bare}(b;\{n_i\})
  &=\int_{-\infty}^{\infty}\dd\omega\,e^{-\ii\lambda\omega}
    \bm S_{\rm bare}(\omega,\eta;\{n_i\}),\\
  \bm S_{\rm bare}(\omega,\eta;\{n_i\})
  &=\langle 0|\overline{\bm T}[\bm O_s^\dagger(0)]
   \delta\left(\omega-\eta\cdot {\hat p}\right)\bm T[\bm O_s(0)]|0\rangle\,,
 \end{aligned}
 \label{eq:measurement-linearization}
\end{equation}
where $\hat p^\mu$ is an operator selecting the total momentum of the soft radiation in the final state, and $b^\mu=\lambda\eta^\mu$, with $\eta^\mu$ a dimensionless four-vector.
We first consider a future-directed timelike vector $\eta^\mu$, for which $\omega = \eta\cdot\hat p \geq 0$.
We perform the IBP reduction at fixed $\omega$ and then obtain the position-space soft function by a one-dimensional Fourier transform.
Dimensional analysis implies that the bare $n$-loop contribution in momentum space is proportional to $\omega^{-1}(\eta^2\mu^2/4\omega^2)^{n\epsilon}$.
The Fourier transform acts only on this prefactor,
\begin{equation}
 \int_0^\infty\,\dd\omega\,e^{-\ii\lambda\omega}
 \frac{1}{\omega} \left(\frac{\eta^2\mu^2}{4\omega^2}\right)^{n\epsilon}
 =e^{2n\epsilon(L_\eta-\gamma_E)}\Gamma(-2n\epsilon),
 \label{eq:radial-transform}
\end{equation}
where $L_\eta=\ln(\ii\lambda\sqrt{\eta^2}\mu/b_0)$.
Having factored out the $\omega$ dependence, we analytically continue the remaining functions of $\eta$ to the regulated TMD configuration in eq.~\eqref{eq:rapidity-regulator}, for which
\begin{equation}
 \lambda=-\ii b_T,\qquad
 \eta^\mu=(\alpha,\ii\cos\phi_b,\ii\sin\phi_b,0),\qquad
 \eta^2=1+\alpha^2.
 \label{eq:eta-continuation}
\end{equation}
Since $\ii\lambda=b_T>0$, the Fourier transform in eq.~\eqref{eq:radial-transform} reduces to a Laplace transform.
At leading power in $\alpha$, $L_\eta=\ln(\mu b_T\sqrt{1+\alpha^2}/b_0)$ reduces to $\ln(\mu b_T/b_0)$.

To calculate the two-loop soft function, we generate the relevant Feynman diagrams with \texttt{QGRAF}~\cite{Nogueira:1993qgraf}.
Using reverse unitarity~\cite{Anastasiou:2002yz,Anastasiou:2003yy,Cutkosky:1960sp}, we rewrite the on-shell and measurement delta functions as cut propagators,
\begin{align}
 \delta^+(k^2)&=\theta(k^0)\frac{1}{2\pi\ii}
 \left(\frac{1}{k^2-\ii0}-\frac{1}{k^2+\ii0}\right), \nonumber\\
 \delta(\omega-\eta\cdot k)&=\frac{1}{2\pi\ii}
 \left(\frac{1}{\omega-\eta\cdot k-\ii0}-\frac{1}{\omega-\eta\cdot k+\ii0}\right)\,,
 \label{eq:reverse-unitarity}
\end{align}
and then reduce all momentum-space integrals to master integrals (MIs) via integration-by-parts (IBP) identities.
The MIs are evaluated by solving differential equations (DEs) with respect to the independent dimensionless kinematic variables
\begin{equation}
 \rho_{ij}=\frac{\eta^2\,n_i\cdot n_j}{2(n_i\cdot\eta)(n_j\cdot\eta)}
 =\frac{b^2\,n_i\cdot n_j}{2(n_i\cdot b)(n_j\cdot b)}\,,
 \label{eq:rho-definition}
\end{equation}
which are Lorentz invariant and unchanged under independent rescalings of the vectors $n_i$.

\begin{figure}[t]
 \centering
 \begin{minipage}{0.32\textwidth}
  \centering
  \includegraphics[width=\linewidth,trim=45 35 45 35,clip]{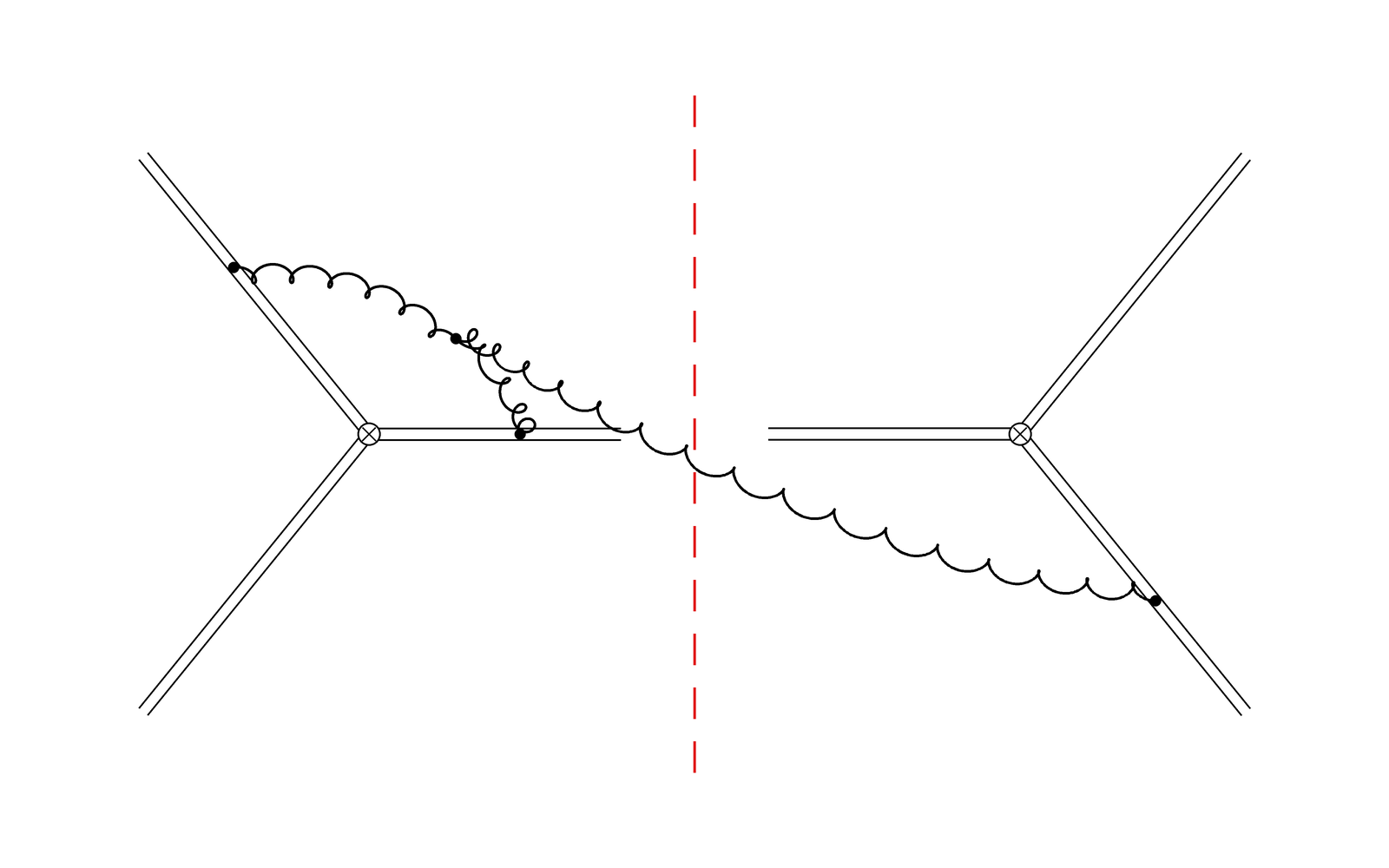}\\[-0.5ex]
  {\small (a)}
 \end{minipage}\hfill
 \begin{minipage}{0.32\textwidth}
  \centering
  \includegraphics[width=\linewidth,trim=45 35 45 35,clip]{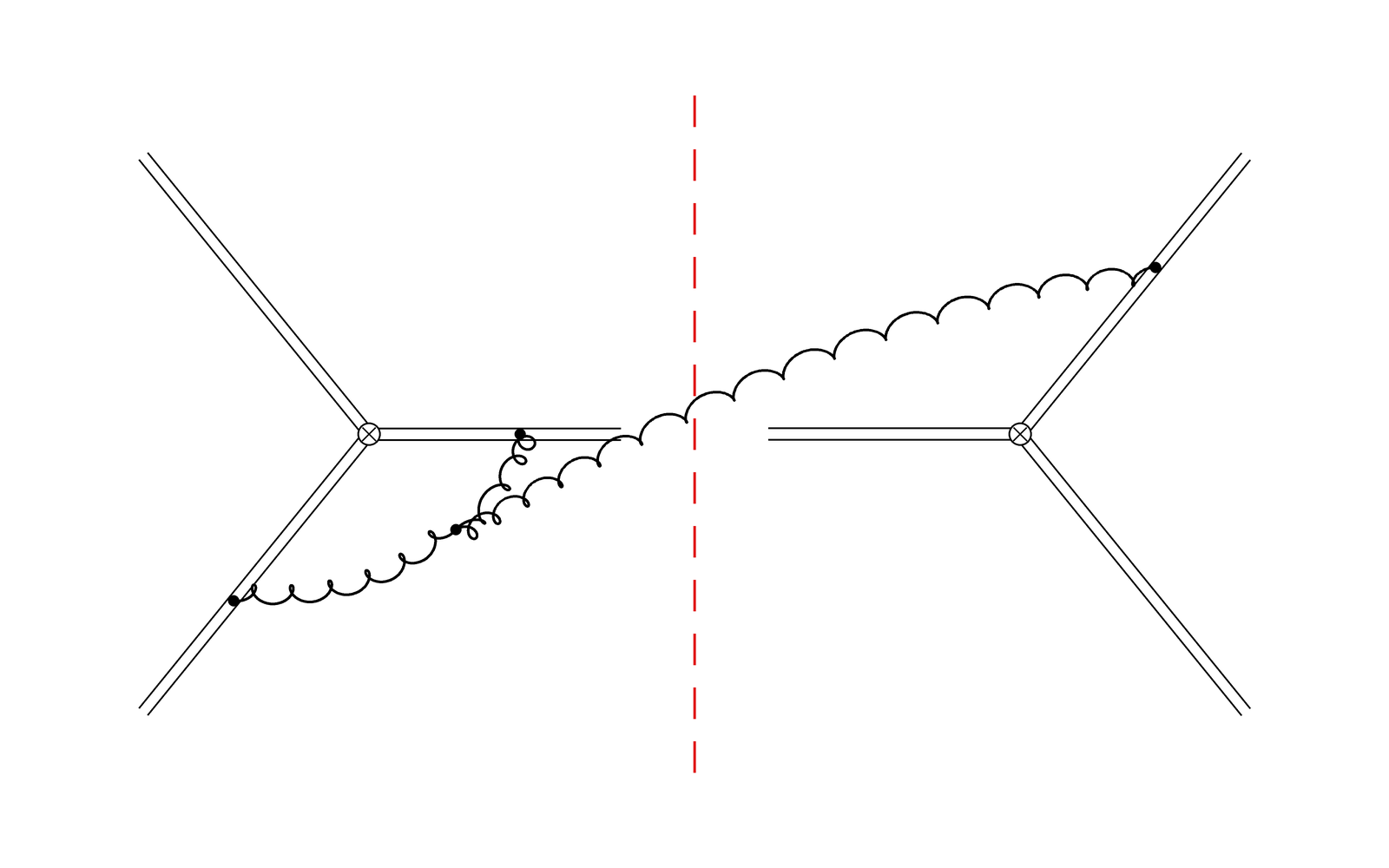}\\[-0.5ex]
  {\small (b)}
 \end{minipage}\hfill
 \begin{minipage}{0.32\textwidth}
  \centering
  \includegraphics[width=\linewidth,trim=45 35 45 35,clip]{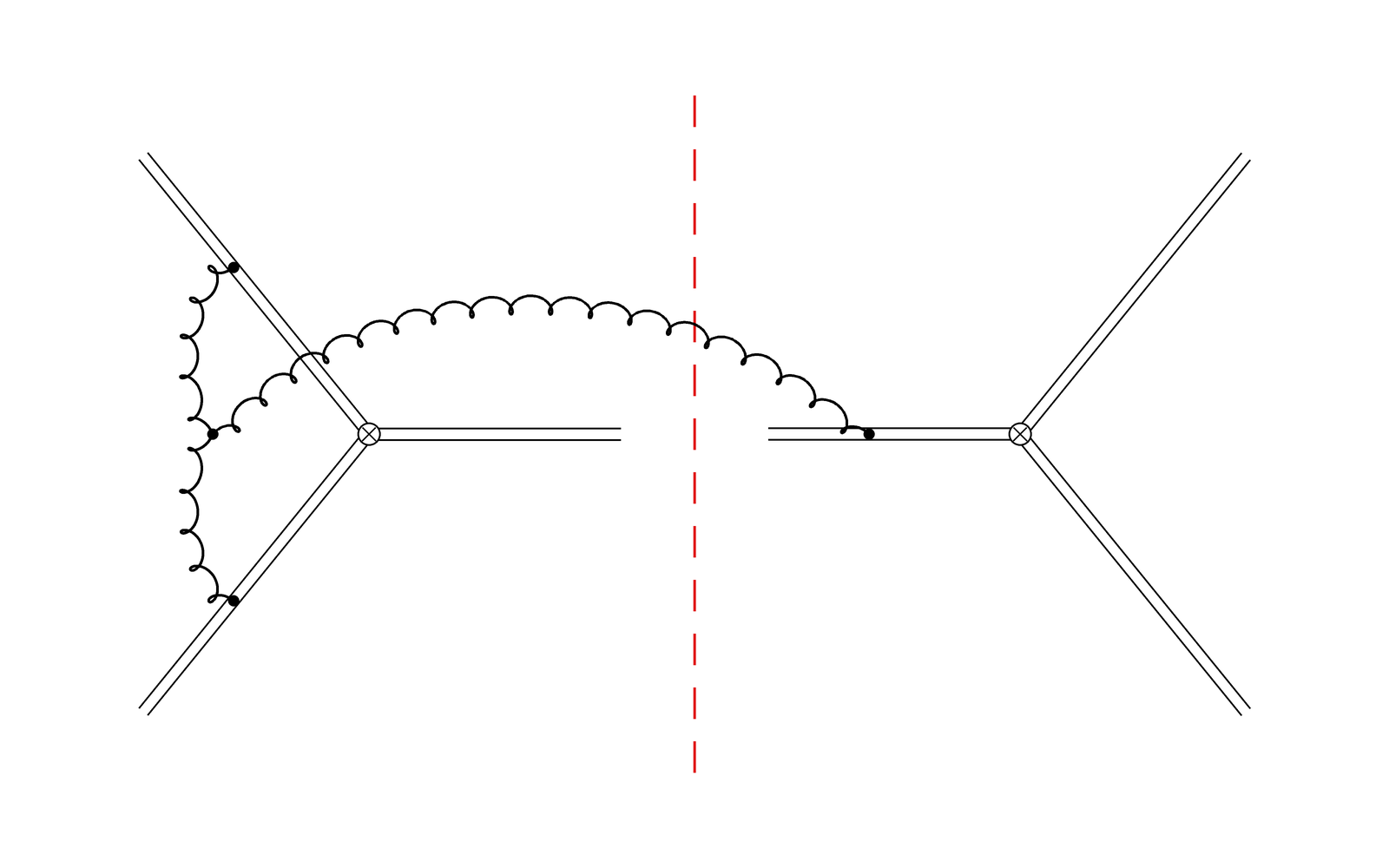}\\[-0.5ex]
  {\small (c)}
 \end{minipage}
 \caption{Representative cut diagrams for the three real-virtual tripole integral families.
 Double lines denote lightlike Wilson lines and wavy lines denote gluons; the vertical dashed line marks the final-state cut.}%
 \label{fig:tripole-topologies}
\end{figure}

For the dipole correlation between partons $i$ and $j$, the two-loop contribution reduces to nine double-real and two real-virtual MIs, which depend on a single kinematic variable $\rho_{ij}$.
For the tripole correlation between partons $i$, $j$ and $k$, as shown in figure~\ref{fig:tripole-topologies}, the two-loop contribution reduces to fifteen MIs in the three integral families.
These integrals depend on the three kinematic variables $\rho_{ij}$, $\rho_{ik}$ and $\rho_{jk}$.
The MIs for both the dipole and tripole contributions are evaluated by using the method of canonical DEs~\cite{Henn:2013pwa}, which are obtained by choosing a basis of the MIs with uniform transcendental weight (UT).

In terms of $(\rho_{ij},\rho_{ik},\rho_{jk})$, the canonical DEs for the MIs of the tripole contribution contain a single square root $r$, defined by
\begin{equation}
 \begin{aligned}
 r^2=\Delta={}&\rho_{ij}^2+\rho_{ik}^2+\rho_{jk}^2
 -2(\rho_{ij}\rho_{ik}+\rho_{ij}\rho_{jk}+\rho_{ik}\rho_{jk})
 +4\rho_{ij}\rho_{ik}\rho_{jk}.
 \end{aligned}
 \label{eq:exclusive-root-definition}
\end{equation}
We rationalize $r$ by changing variables to $(x_1,x_2,x_3)$,
\begin{equation}
 \rho_{ij}=\frac{1}{1+x_1^2},\qquad
 \rho_{ik}=\frac{x_2^2}{1+x_2^2},\qquad
 \rho_{jk}=\frac{(1-x_1x_2x_3)(1-x_1x_2/x_3)}
 {(1+x_1^2)(1+x_2^2)},
 \label{eq:exclusive-rationalization}
\end{equation}
which gives
\begin{equation}
 r=\frac{x_1x_2(x_3-x_3^{-1})}{(1+x_1^2)(1+x_2^2)}.
 \label{eq:exclusive-perfect-square}
\end{equation}
On the physical timelike domain $x_1,x_2>0$ and $x_3=e^{\ii\varphi}$ with $0<\varphi<\pi$, this fixes the branch $r=\ii\sqrt{-\Delta}$.
The boundary conditions are determined analytically at $(x_1,x_2,x_3)=(0,1,\ii)$, i.e.\ $(\rho_{ij},\rho_{ik},\rho_{jk})=(1,1/2,1/2)$, and verified numerically against \texttt{AMFlow}~2.0~\cite{Liu:2017jxz,Liu:2021wks,liuDeterminingFeynmanIntegrals2022,huangAMFlow20Significant2026,liuCalculationFeynmanLoop2021,liuAutomaticComputationFeynman2022}.
By integrating the canonical DEs successively along $x_1$, $x_2$, and $x_3$, the MIs of the tripole contribution can be expressed in terms of Goncharov polylogarithms (GPLs)~\cite{Goncharov:2001iea,Duhr:2019tlz}.

Rather than analytically expanding the exclusive GPL expressions as $\alpha\to0^+$, we obtain the tripole contribution for the TMD soft function by solving the canonical DEs directly in regulated TMD kinematics and extracting the leading-power terms during the evolution.
Using the partonic center-of-mass variables $y=\cos\theta$ and $a=\ii\sin\theta\cos\phi_b$ (with $a=0$ for the one-dimensional measurement), we parametrize the integration paths in the space of the invariants $\rho_{ij}$ for the $(1,2,3)$ and $(1,3,4)$ tripoles as
\begin{align}
 (1,2,3):\quad
 \rho_{12}&=\frac{1}{\alpha^2}\,,&
 \rho_{13}&=\frac{1-y}{2\alpha(\alpha-a)}\,,&
 \rho_{23}&=\frac{1+y}{2\alpha(\alpha-a)}\,,
 \label{eq:sij-12k}\\
 (1,3,4):\quad
 \rho_{34}&=\frac{1}{\alpha^2-a^2}\,,&
 \rho_{13}&=\frac{1-y}{2\alpha(\alpha-a)}\,,&
 \rho_{14}&=\frac{1+y}{2\alpha(\alpha+a)}\,.
 \label{eq:sij-34i}
\end{align}
The $(1,2,4)$ parametrization follows from eq.~\eqref{eq:sij-12k} by replacing $(y,a)\to(-y,-a)$ and $(\rho_{13},\rho_{23})\to(\rho_{14},\rho_{24})$, while $(2,3,4)$ follows from eq.~\eqref{eq:sij-34i} by taking $y\to-y$ at fixed $a$ and relabeling $(\rho_{13},\rho_{14})\to(\rho_{23},\rho_{24})$.
The physical TMD expressions for $\rho_{ij}$ contain an additional factor of $\eta^2=1+\alpha^2$ in the numerator, which tends to unity as $\alpha\to0^+$.
For the TMD soft function, we first evolve the DEs in $\alpha$ from $\alpha=1$ to $\alpha\to0^+$, and extract all leading-power terms in $\alpha$, including powers of $\ln\alpha$.
Then the evolution in the remaining kinematic variables is performed with $\alpha\to0^+$.

To rationalize the regulator dependence, we set
\begin{equation}
 \alpha=\frac{2x_1}{1+x_1^2}\,,\qquad 0<x_1\leq1\,,
 \label{eq:tmd-regulator-rationalization}
\end{equation}
so that $\alpha\to0^+$ corresponds to $x_1\to0^+$ with $\ln\alpha=\ln(2x_1)+\mathcal O(x_1^2)$.
The one-dimensional tripole DEs are then already rational in $(x_1,y)$.
For the two-dimensional measurement, the angular square root $\sqrt{1+a^2-y^2}$ is rationalized via
\begin{equation}
 y=\frac{-1+x_2^2+x_3^2}{1+x_2^2-x_3^2}\,,\qquad
 a=\frac{2x_2x_3}{1+x_2^2-x_3^2}\,.
 \label{eq:two-dimensional-rationalization}
\end{equation}
For $-1<y<1$ and $|\operatorname{Im}(a)|<\sqrt{1-y^2}$, the inverse transformation on the branch $x_2>0$ reads
\begin{equation}
 x_2=\frac{1+y}{\sqrt{1+a^2-y^2}}=\frac{\cot(\theta/2)}{|\sin\phi_b|}>0\,,\qquad
 x_3=\frac{a}{\sqrt{1+a^2-y^2}}=\ii\frac{\cos\phi_b}{|\sin\phi_b|}\,.
 \label{eq:physical-rational-variables}
\end{equation}
We first evolve the DEs in $x_1$ from $x_1=1$ towards $x_1=0$ at fixed $(x_2,x_3)=(1,0)$, corresponding to $y=a=0$.
At each order in $\epsilon$, we expand the solution to leading power as $x_1\to0^+$, keeping all powers of $\ln x_1$.
To continue away from $x_3=0$, we resolve the overlapping singularities at $x_1=x_3=0$ by substituting $x_3=x_1r_{\mathrm m}$ into the full finite-regulator DEs at $x_2=1$ and taking the leading-power limit as $x_1\to0^+$ at fixed $r_{\mathrm m}$.
We solve the resulting DEs in $r_{\mathrm m}$ with boundary conditions at $r_{\mathrm m}=0$ provided by the preceding $x_1$ evolution.
The large-$|r_{\mathrm m}|$ behavior of this solution determines the boundary conditions for the subsequent angular DEs through matching in the overlap region $x_1\ll|x_3|\ll1$.
We then evolve in $x_2$ and $x_3$, with branches continued from the finite-regulator solution.

For the $(3,4,i)$ tripoles, it is convenient to adopt an alternative parametrization with a smaller GPL alphabet,
\begin{equation}
 u=\frac{x_2}{1-x_3}\,,\qquad v=\frac{2x_3}{1+x_3}\,,\qquad
 y=\frac{u^2(1-v)-1}{1+u^2(1-v)}\,,\qquad
 a=\frac{uv}{1+u^2(1-v)}\,.
 \label{eq:compact-rational-chart}
\end{equation}
We obtain identical results for the $(3,4,i)$ tripoles in the $(x_2,x_3)$ and $(u,v)$ parametrizations.
By using \texttt{PolyLogTools}~\cite{Duhr:2019tlz}, we apply functional identities among polylogarithms to obtain the compact expressions in eqs.~\eqref{eq:tripole134-2d} and~\eqref{eq:tripole234-2d}, which involve only logarithms and dilogarithms.

\section{Two-loop results}\label{sec:two-loop-results}

\subsection{Dipole contributions}\label{sec:dipoles}\label{sec:two-dimensional-dipoles}

The NNLO exclusive dipole soft function was first computed in ref.~\cite{Li:2011zp}.
For generic non-back-to-back directions, the dipole contribution is known at NNLO for the one-dimensional measurement~\cite{Gao:2023ivm} and at NLO for the two-dimensional measurement~\cite{Fu:2026nkd}.
Here we reproduce the NNLO exclusive dipole via IBP reduction and DEs and project it onto both TMD measurements using the exponential regulator.

For all three measurements in eq.~\eqref{eq:three-projections}, the renormalized dipole contribution to the exponent in eq.~\eqref{eq:web-decomposition} takes the form
\begin{equation}
 \bm S_{\rm dip}
 =\sum_{i<j}\bigl(-\mathbf{T}_i\!\cdot\!\mathbf{T}_j\bigr)
 \left[\as f_1^{ij}
 +\as^2\left(C_A f_A^{ij}+T_F n_f f_f^{ij}\right)\right]
 +\mathcal O(\as^3)\,.
 \label{eq:dipole-exponent-normalization}
\end{equation}
Here the coefficients $f_X^{ij}$ with $X=1,A,f$ are given by $g_X$, $f_X^{ij,\mathrm{1d}}$, and $f_X^{ij,\mathrm{2d}}$ for the exclusive, one-dimensional TMD, and two-dimensional TMD measurements, respectively, as shown in eqs.~\eqref{eq:universal-f1}--\eqref{eq:universal-ff}, \eqref{eq:dipole-shift}, \eqref{eq:two-dimensional-projection} and~\eqref{eq:jet-jet-coefficients}.
At fixed $b^2$ and $\mu$, the exclusive coefficients $g_X$ depend on the Wilson-line directions only through the kinematic variable $\rho_{ij}$ defined in eq.~\eqref{eq:rho-definition}.

For the two TMD measurements, we analytically continue the exclusive result to the regulated separation in eq.~\eqref{eq:rapidity-regulator} and expand it to leading power in $\alpha$ as $\alpha\to0^+$.
With the normalization $n_i^0=1$, we have
\begin{equation}
 b^2=-(1+\alpha^2)b_T^2\,,
 \qquad
 n_i\cdot b=-\ii\alpha b_T-\bm n_{i,T}\cdot\bm b_T\,.
 \label{eq:regulated-dipole-products}
\end{equation}
The small-$\alpha$ behavior of $\rho_{ij}$ thus depends on the orientation of $\bm b_T$ relative to the Born scattering plane.

For the one-dimensional TMD measurement, we set $\bm b_T=(0,b_y)$ and introduce the logarithms
\begin{equation}
 L_{b_y}=\ln\frac{\mu^2b_y^2}{b_0^2}\,,\qquad
 L_{r_y}=\ln\frac{\nu^2b_y^2}{b_0^2}=-2\ln\alpha\,.
 \label{eq:one-dimensional-logs}
\end{equation}
Since all four Wilson-line directions lie in the $x$-$z$ plane, we have $n_i\cdot b=-\ii\alpha|b_y|$ for all $i$.
It follows that
\begin{equation}
 \rho_{ij}=\frac{n_i\cdot n_j}{2}\frac{1+\alpha^2}{\alpha^2}\,,\qquad
 \ln\rho_{ij}=L_{r_y}+\ln\frac{n_i\cdot n_j}{2}+\mathcal O(\alpha^2)\,.
 \label{eq:exclusive-to-tmd-rule}
\end{equation}
All six dipoles therefore admit a large-$\rho_{ij}$ expansion.
Using eq.~\eqref{eq:exclusive-large-rho}, we obtain
\begin{equation}
 f_X^{ij,\mathrm{1d}}
 =f_X^{12}\!\left(L_{b_y},L_{r_y}+\ln\frac{n_i\cdot n_j}{2}\right),
 \qquad X=1,A,f\,,
 \label{eq:dipole-shift}
\end{equation}
where $f_X^{12}$ are the connected back-to-back TMD dipole coefficients given in eqs.~\eqref{eq:bb-f1}--\eqref{eq:bb-ff}.
The dependence on the Wilson-line directions is thus entirely accounted for by a shift of the rapidity logarithm, in agreement with refs.~\cite{Li:2016ctv,Gao:2023ivm}.

For the two-dimensional TMD measurement, we write $\bm b_T=b_T(\cos\phi_b,\sin\phi_b)$ and define
\begin{equation}
 L_b=\ln\frac{\mu^2b_T^2}{b_0^2}\,,\qquad
 L_r=\ln\frac{\nu^2b_T^2}{b_0^2}=-2\ln\alpha\,.
 \label{eq:appendix-dipole-logs}
\end{equation}
For generic azimuthal angles, $\bm b_T$ has nonvanishing projections onto both jet directions.
At fixed Born kinematics and fixed $\phi_b$ with $\cos\phi_b\ne0$, eqs.~\eqref{eq:rho-definition} and~\eqref{eq:regulated-dipole-products} give
\begin{equation}
 \begin{aligned}
  \rho_{12}&\sim\alpha^{-2}\,,\\
  \rho_{ij}&\sim\alpha^{-1}\,,\qquad i=1,2,\quad j=3,4\,,\\
  \rho_{34}&\to\rho_{34}^{(0)}
  =\frac{\cosh^2[(\eta_3-\eta_4)/2]}{\cos^2\phi_b}\,.
 \end{aligned}
 \label{eq:two-dimensional-invariants}
\end{equation}
For the beam-beam and beam-jet dipoles, the expansion at large $|\rho_{ij}|$ again yields
\begin{equation}
 f_X^{ij,\mathrm{2d}}
 =f_X^{12}\!\left(L_b,\lim_{\alpha\to0^+}\ln\rho_{ij}\right),
 \qquad X=1,A,f\,,
 \label{eq:two-dimensional-projection}
\end{equation}
where, as in ref.~\cite{Li:2016ctv}, the limit symbol denotes the sum of all terms of the form $\alpha^0\ln^n\alpha$ with $n\ge0$.
For the jet-jet dipole, $\rho_{34}$ approaches a finite value, so that we can evaluate the exclusive coefficients directly at $\rho_{34}=\rho_{34}^{(0)}$ and $b^2=-b_T^2$.
This dipole contains no rapidity logarithms.
The explicit results for all three classes of dipoles are given in appendix~\ref{app:dipoles-2d}.

For the beam-jet and jet-jet dipoles, the limits $\alpha\to0^+$ and $\phi_b\to\pi/2$ do not commute.
At $\phi_b=\pi/2$, the projections of $\bm b_T$ onto both jet directions vanish, and all six $\rho_{ij}$ scale as $\alpha^{-2}$.
To recover the one-dimensional result in eq.~\eqref{eq:dipole-shift}, one must therefore set $\phi_b=\pi/2$ before expanding in $\alpha$.

\subsection{Tripole contributions}\label{sec:tripoles}

The bare two-loop tripole coefficient $\bm S_{\rm tri,bare}^{(2)}$ is the sum of the four contributions $\bm S_{ijk,\rm bare}^{(2)}$ with $1\le i<j<k\le4$.
Using color conservation~\cite{Catani:1996vz}, $\sum_{i=1}^4\mathbf{T}_i^a=0$, and the commutation relations $[\mathbf{T}_i^a,\mathbf{T}_j^b]=\ii\delta_{ij}f^{abc}\mathbf{T}_i^c$, we find that only one color tensor is independent,
\begin{equation}
 \ii f^{abc}\mathbf{T}_1^a\mathbf{T}_3^b\mathbf{T}_4^c
 =-\ii f^{abc}\mathbf{T}_1^a\mathbf{T}_2^b\mathbf{T}_4^c
 =-\ii f^{abc}\mathbf{T}_2^a\mathbf{T}_3^b\mathbf{T}_4^c
 =\ii f^{abc}\mathbf{T}_1^a\mathbf{T}_2^b\mathbf{T}_3^c\,.
 \label{eq:tripole-color-relations}
\end{equation}
As commutators of dipole operators, the tripole color factors have real matrix elements in any basis in which the dipole matrices are real.

For the exclusive soft function, we distinguish two classes of tripoles according to the phases of the one-loop soft-gluon current~\cite{Catani:2000pi}.
We denote the tripoles with two incoming lines, $(1,2,k)$, by $X=\mathrm I$ and those with two outgoing lines, $(i,3,4)$, by $X=\mathrm O$.
We order the latter cyclically as $(3,4,i)$, so that the first two lines in each class are back-to-back in the partonic center-of-mass frame.
For each triplet we write
\begin{equation}
 \bm S_{ijk,\rm bare}^{\mathrm{ex},(2)}
 = \ii f^{abc}\mathbf{T}_i^a\mathbf{T}_j^b\mathbf{T}_k^c\,
 e^{4\epsilon L_\eta} \mathcal C_X(\rho_{ij},\rho_{ik},\rho_{jk};\epsilon),
 \label{eq:exclusive-tripole-normalization}
\end{equation}
where $L_\eta$ is defined below eq.~\eqref{eq:radial-transform}.
Applying the Fourier transform in $\omega$ with $n=2$ to a linear combination of the fifteen UT master integrals yields $e^{4\epsilon L_\eta}\mathcal C_X$.
Solving the exclusive DE system in the rational parametrization of eq.~\eqref{eq:exclusive-rationalization}, we obtain
\begin{equation}
 \mathcal C_X
 =\frac{\mathcal C_X^{(-2)}}{\epsilon^2}
 +\frac{\mathcal C_X^{(-1)}}{\epsilon}
 +\mathcal C_X^{(0)}+\mathcal O(\epsilon),
 \label{eq:exclusive-tripole-laurent}
\end{equation}
where the Laurent coefficients depend only on $\rho_{ij}$, $\rho_{ik}$ and $\rho_{jk}$.
For the pole coefficients we find
\begin{equation}
 \mathcal C_{\mathrm O}^{(-2)}=\mathcal C_{\mathrm O}^{(-1)}=0,
 \qquad
 \mathcal C_{\mathrm I}^{(-2)}=-8\ii\pi\ln\frac{\rho_{jk}}{\rho_{ik}}.
 \label{eq:exclusive-tripole-poles}
\end{equation}
The outgoing tripoles are therefore finite as $\epsilon\to0$, whereas the incoming tripoles contain double and single poles.
We provide $\mathcal C_{\mathrm O}^{(0)}$, $\mathcal C_{\mathrm I}^{(-1)}$ and $\mathcal C_{\mathrm I}^{(0)}$ in the ancillary files, together with the expansion of $e^{4\epsilon L_\eta}\mathcal C_X$ through $\mathcal O(\epsilon^0)$.
These results are expressed in terms of GPLs~\cite{Goncharov:2001iea,Duhr:2019tlz} and have a maximum transcendental weight of four.
Using \texttt{AMFlow}~2.0, we have numerically checked the Laurent expansions of all four exclusive tripole contributions through the finite term at five kinematic points.
Summing the four triplets via eq.~\eqref{eq:tripole-color-relations} gives
\begin{align}
 \bm S_{\rm tri,bare}^{\mathrm{ex},(2)}
 =\ii f^{abc}\mathbf{T}_1^a\mathbf{T}_2^b\mathbf{T}_3^c\,e^{4\epsilon L_\eta}\Bigl[&
  \mathcal C_{\mathrm I}(\rho_{12},\rho_{13},\rho_{23})
 -\mathcal C_{\mathrm I}(\rho_{12},\rho_{14},\rho_{24})\nonumber\\
 &+\mathcal C_{\mathrm O}(\rho_{34},\rho_{13},\rho_{14})
 -\mathcal C_{\mathrm O}(\rho_{34},\rho_{23},\rho_{24})\Bigr]
 +\mathcal O(\epsilon)\,,
 \label{eq:exclusive-four-tripole-sum}
\end{align}
evaluated at a common separation $b^\mu$ and $L_\eta$.
Inserting the pole coefficients in eq.~\eqref{eq:exclusive-tripole-poles}, we obtain
\begin{equation}
 \begin{aligned}
  \bigl[\bm S_{\rm tri,bare}^{\mathrm{ex},(2)}\bigr]_{\epsilon^{-2}}
  &=\ii f^{abc}\mathbf{T}_1^a\mathbf{T}_2^b\mathbf{T}_3^c\,
    \left(- 8\ii\pi\ln\frac{\rho_{23}\rho_{14}}{\rho_{13}\rho_{24}}\right)
      =-16\pi f^{abc}\mathbf{T}_1^a\mathbf{T}_2^b\mathbf{T}_3^c
    \ln\frac{\hat t}{\hat u}\,,
 \end{aligned}
 \label{eq:exclusive-four-tripole-pole}
\end{equation}
where $\hat t=(p_1-p_3)^2<0$ and $\hat u=(p_1-p_4)^2<0$ in the physical Born region.

The TMD tripoles contain no rapidity logarithms and are invariant under longitudinal boosts, allowing us to evaluate them in the partonic center-of-mass frame~\eqref{eq:partonic-com-momenta} and apply the resulting expressions directly in the hadronic frame.
For the one-dimensional measurement ($a=0$), which was also studied in ref.~\cite{Gao:2023ivm}, the $(1,3,4)$ and $(2,3,4)$ contributions vanish, while the $(1,2,3)$ and $(1,2,4)$ contributions are equal upon using eq.~\eqref{eq:tripole-color-relations}.
The bare two-loop tripole coefficient therefore reads
\begin{equation}
 \bm S_{\rm tri,bare}^{\mathrm{1d},(2)}
 =-16\pi f^{abc}\mathbf{T}_1^a\mathbf{T}_2^b\mathbf{T}_3^c\,e^{2\epsilon L_{b_y}}
 \ln\frac{\hat t}{\hat u}
 \left[\frac{1}{\epsilon^2}+\frac{\pi^2}{6}+\mathcal O(\epsilon)\right],
 \label{eq:tripole-1d}
\end{equation}
where $\hat t/\hat u=(1-\cos\theta)/(1+\cos\theta)$.
Its renormalization is given in appendix~\ref{app:renormalization-1d-tripole}.

For the two-dimensional TMD measurement, we compute all four tripole contributions by solving the regulated DEs as outlined in section~\ref{sec:calculation}.
For the two triplets involving both incoming Wilson lines, we find
\begin{align}
 \bm S_{123,\rm bare}^{\mathrm{2d},(2)}
 &=8\pi f^{abc}\mathbf{T}_1^a\mathbf{T}_2^b\mathbf{T}_3^c\,e^{2\epsilon L_b}
 \ln\frac{\hat t}{\hat u}
 \left[-\frac1{\epsilon^2}-\frac{\pi^2}{6}+\mathcal O(\epsilon)\right],
 \label{eq:tripole123-2d}\\
 \bm S_{124,\rm bare}^{\mathrm{2d},(2)}
 &=8\pi f^{abc}\mathbf{T}_1^a\mathbf{T}_2^b\mathbf{T}_4^c\,e^{2\epsilon L_b}
 \ln\frac{\hat t}{\hat u}
 \left[\frac1{\epsilon^2}+\frac{\pi^2}{6}+\mathcal O(\epsilon)\right],
 \label{eq:tripole124-2d}
\end{align}
which are independent of $\phi_b$ through $\mathcal O(\epsilon^0)$.
The contributions from the two triplets involving both outgoing Wilson lines are finite and depend on the azimuthal angle $\phi_b$,
\begin{align}
 \bm S_{134,\rm bare}^{\mathrm{2d},(2)}
 &=8\pi f^{abc}\mathbf{T}_1^a\mathbf{T}_3^b\mathbf{T}_4^c\,e^{2\epsilon L_b}
 \left[\ln\frac{\hat t}{\hat u}+\ii\pi\operatorname{sgn}(\cos\phi_b)\right]\nonumber\\
 &\qquad\times\left[\frac{\pi^2}{6}-\operatorname{Li}_2(1-\chi)\right]
 +\mathcal O(\epsilon)\,,
 \label{eq:tripole134-2d}\\
 \bm S_{234,\rm bare}^{\mathrm{2d},(2)}
 &=8\pi f^{abc}\mathbf{T}_2^a\mathbf{T}_3^b\mathbf{T}_4^c\,e^{2\epsilon L_b}
 \left[-\ln\frac{\hat t}{\hat u}+\ii\pi\operatorname{sgn}(\cos\phi_b)\right]\nonumber\\
 &\qquad\times\left[\frac{\pi^2}{6}-\operatorname{Li}_2(1-\chi)\right]
 +\mathcal O(\epsilon)\,,
 \label{eq:tripole234-2d}
\end{align}
where the invariant $\chi$ is given in terms of $b_\perp^\mu=(0,\bm b_T,0)$ ($b_T^2=-b_\perp^2$) by
\begin{equation}
 \chi=\frac{2(b_\perp\cdot p_3)(b_\perp\cdot p_4)}{b_\perp^2(p_3\cdot p_4)}
 =\sin^2\theta\cos^2\phi_b\in[0,1]\,.
 \label{eq:chi-definition}
\end{equation}
The common imaginary term $\ii\pi\operatorname{sgn}(\cos\phi_b)$ in eqs.~\eqref{eq:tripole134-2d} and~\eqref{eq:tripole234-2d} arises from the analytic continuation of $\ln(\rho_{i3}/\rho_{i4})$ for $i=1,2$, respectively, according to eq.~\eqref{eq:rapidity-regulator}.
Both $\bm S_{134,\rm bare}^{\mathrm{2d},(2)}$ and $\bm S_{234,\rm bare}^{\mathrm{2d},(2)}$ vanish continuously as $\cos\phi_b\to0$.
By eq.~\eqref{eq:tripole-color-relations}, the $(1,3,4)$ and $(2,3,4)$ color factors have opposite signs, so the terms proportional to $\operatorname{sgn}(\cos\phi_b)$ cancel in the sum.
The $(1,2,3)$ and $(1,2,4)$ contributions add.
We thus obtain
\begin{equation}
 \bm S_{\rm tri,bare}^{\mathrm{2d},(2)}
 =-16\pi f^{abc}\mathbf{T}_1^a\mathbf{T}_2^b\mathbf{T}_3^c\,e^{2\epsilon L_b}
 \ln\frac{\hat t}{\hat u}
 \left[\frac1{\epsilon^2}+\operatorname{Li}_2(1-\chi)+\mathcal O(\epsilon)\right].
 \label{eq:tripole-2d}
\end{equation}
The double pole agrees with those in eqs.~\eqref{eq:exclusive-four-tripole-pole} and~\eqref{eq:tripole-1d}.
Unlike the fixed-angle beam-jet and jet-jet dipoles, the summed tripole in eq.~\eqref{eq:tripole-2d} reduces continuously to the one-dimensional result in eq.~\eqref{eq:tripole-1d} at $\phi_b=\pi/2$, where $\chi=0$ and $\operatorname{Li}_2(1)=\pi^2/6$.
The renormalization of $\bm S_{\rm tri,bare}^{\mathrm{2d},(2)}$ is performed in section~\ref{sec:renormalization-2d-tripole}.

\subsection{Full two-loop result}\label{sec:full-two-loop-result}

Combining the dipole and tripole contributions according to eq.~\eqref{eq:web-decomposition} determines the complete global soft functions through NNLO.
Since products of $\bm S_{\rm dip}$ and $\as^2\bm S_{\rm tri}^{(2)}$ first contribute at $\mathcal O(\as^3)$, expanding the exponential gives the perturbative coefficients in eq.~\eqref{eq:bare-expansion},
\begin{align}
 \bm S^{(1)}&=\sum_{i<j}\bigl(-\mathbf{T}_i\!\cdot\!\mathbf{T}_j\bigr)f_1^{ij}\,, \nonumber\\
 \bm S^{(2)}&=\frac{1}{2}\bigl(\bm S^{(1)}\bigr)^2
  +\sum_{i<j}\bigl(-\mathbf{T}_i\!\cdot\!\mathbf{T}_j\bigr)
   \bigl(C_A f_A^{ij}+T_F n_f f_f^{ij}\bigr)
  +\bm S_{\rm tri}^{(2)}\,.
 \label{eq:full-fixed-order}
\end{align}
The same expansion holds at the bare level in terms of the bare dipole coefficients and the bare tripoles in eqs.~\eqref{eq:exclusive-four-tripole-sum}, \eqref{eq:tripole-1d}, and~\eqref{eq:tripole-2d}.

After $\overline{\mathrm{MS}}$ renormalization, detailed in section~\ref{sec:renormalization-2d} for the two-dimensional measurement and in appendix~\ref{app:renormalization-1d} for the one-dimensional case, the complete one- and two-dimensional TMD soft functions take the compact exponentiated forms
\begin{align}
 \ln\Sone &= \sum_{i<j}\bigl(-\mathbf{T}_i\!\cdot\!\mathbf{T}_j\bigr)
  \Bigl[\as f_1^{ij,\mathrm{1d}}
   +\as^2\bigl(C_A f_A^{ij,\mathrm{1d}}+T_F n_f f_f^{ij,\mathrm{1d}}\bigr)\Bigr] \nonumber\\
 &\quad -16\pi\as^2 f^{abc}\mathbf{T}_1^a\mathbf{T}_2^b\mathbf{T}_3^c
  \ln\frac{\hat t}{\hat u}\,L_{b_y}^2+\mathcal O(\as^3)\,,
 \label{eq:full-soft-1d}
\end{align}
and
\begin{align}
 \ln\Stwo &= \sum_{i<j}\bigl(-\mathbf{T}_i\!\cdot\!\mathbf{T}_j\bigr)
  \Bigl[\as f_1^{ij,\mathrm{2d}}
   +\as^2\bigl(C_A f_A^{ij,\mathrm{2d}}+T_F n_f f_f^{ij,\mathrm{2d}}\bigr)\Bigr] \nonumber\\
 &\quad -16\pi\as^2 f^{abc}\mathbf{T}_1^a\mathbf{T}_2^b\mathbf{T}_3^c
  \ln\frac{\hat t}{\hat u}
  \left[L_b^2+\operatorname{Li}_2(1-\chi)-\frac{\pi^2}{6}\right]
  +\mathcal O(\as^3)\,.
 \label{eq:full-soft-2d}
\end{align}
Here the six one-dimensional dipole coefficients $f_X^{ij,\mathrm{1d}}$ follow from eq.~\eqref{eq:dipole-shift}, while the two-dimensional coefficients $f_X^{ij,\mathrm{2d}}$ are collected in appendix~\ref{app:dipoles-2d}, namely eqs.~\eqref{eq:bb-f1}--\eqref{eq:bb-ff} for the beam-beam pair, eq.~\eqref{eq:beam-jet-shift} for the beam-jet pairs, and eq.~\eqref{eq:jet-jet-coefficients} for the jet-jet pair.
The renormalized tripole terms in eqs.~\eqref{eq:full-soft-1d} and~\eqref{eq:full-soft-2d} correspond to eqs.~\eqref{eq:tripole-renormalized-1d} and~\eqref{eq:tripole-renormalized-2d}, respectively.
For the exclusive soft function, the renormalized dipole contribution is given by eq.~\eqref{eq:dipole-exponent-normalization} with $f_X^{ij}=g_X(\ell_{ij},\rho_{ij})$.
The ancillary files provide the bare two-loop tripole coefficient in eq.~\eqref{eq:exclusive-four-tripole-sum} in terms of GPLs.

At $\phi_b=\pi/2$ ($\chi=0$, $b_y=b_T$), the scale-independent azimuthal remainder $\operatorname{Li}_2(1-\chi)-\pi^2/6$ vanishes and the renormalized tripole in eq.~\eqref{eq:full-soft-2d} smoothly reproduces that of eq.~\eqref{eq:full-soft-1d}, whereas the corresponding dipole reduction requires setting $\phi_b=\pi/2$ prior to expanding in $\alpha$.

\section{Two-dimensional TMD renormalization and evolution}%
\label{sec:renormalization-2d}

In this section, we study the renormalization and scale evolution of the two-dimensional TMD soft function through NNLO.
We denote the dipole contribution to the exponent of the renormalized two-dimensional soft function by $\bm S_{\rm dip}(\bm b_T)$ and the full soft function by $\bm S^{\rm 2d}(\bm b_T)$.
The corresponding one-dimensional calculation is given in appendix~\ref{app:renormalization-1d}.
In section~\ref{sec:renormalization-2d-evolution}, we derive the RG and RRG equations for the full soft function, and in section~\ref{sec:renormalization-2d-tripole}, we present the counterterm subtraction for the NNLO tripole coefficient.

For the Fourier weight $\exp[-b_0k^0/\nu+\ii\bm k_T\cdot\bm b_T]$, Hermitian conjugation reverses the sign of the Fourier phase but leaves the real exponential factor unchanged, yielding
\begin{equation}
 [\bm S^{\rm 2d}(\bm b_T)]^\dagger
 =\bm S^{\rm 2d}(-\bm b_T),
 \label{eq:soft-measurement-conjugation-2d}
\end{equation}
where the dagger denotes the color-space Hermitian adjoint.

We write $\bm Z\equiv\bm Z^{\rm 2d}$ and suppress the measurement label on its perturbative coefficients, whereas the one-dimensional counterterms in appendix~\ref{app:renormalization-1d} carry the label explicitly.
With the conjugation convention in eq.~\eqref{eq:soft-measurement-conjugation-2d}, the ultraviolet renormalization relation reads
\begin{equation}
 \bm S_{\rm bare}^{\rm 2d}(\bm b_T)
 =[\bm Z(-\bm b_T)]^\dagger
   \bm S^{\rm 2d}(\bm b_T)\bm Z(\bm b_T).
 \label{eq:soft-renormalization-2d}
\end{equation}

\subsection{Anomalous dimensions and evolution}%
\label{sec:renormalization-2d-evolution}

The renormalization relation~\eqref{eq:soft-renormalization-2d} implies the RG equation for the soft function~\cite{Kidonakis:1998nf,Kidonakis:1998bk,Aybat:2006mz,Aybat:2006wq}
\begin{align}
 \frac{\dd}{\dd\ln\mu}\bm S^{\rm 2d}(\bm b_T)
 ={}&[\bm\Gamma_\mu^{\rm 2d}(-\bm b_T)]^\dagger\bm S^{\rm 2d}(\bm b_T) +\bm S^{\rm 2d}(\bm b_T)\bm\Gamma_\mu^{\rm 2d}(\bm b_T),
 \label{eq:soft-rg-2d-fixed-angle}
\end{align}
where $\bm\Gamma_\mu^{\rm 2d}$ is the full soft anomalous dimension given in eq.~\eqref{eq:soft-gamma-2d-fixed-angle}.
The rapidity evolution is color diagonal through NNLO,
\begin{equation}
 \frac{\dd}{\dd\ln\nu}\bm S^{\rm 2d}(\bm b_T)
 =(C_1+C_2)K_\nu(L_b,\as)\bm S^{\rm 2d}(\bm b_T),
 \label{eq:soft-rapidity-rg-2d}
\end{equation}
where $C_i$ is the quadratic Casimir of leg $i$ and $K_\nu$ is the standard rapidity kernel:
\begin{equation}
 K_\nu(L_b,\as)
 =-4\as L_b+\as^2\left(-2\beta_0 L_b^2
       -\gamma_1^{\rm cusp}L_b+\gamma_1^r\right)  +\mathcal O(\as^3).
 \label{eq:soft-rapidity-kernel}
\end{equation}
Here $\gamma_1^{\rm cusp}$ and $\gamma_1^r$ are the two-loop coefficients of the cusp anomalous dimension and of the non-cusp rapidity anomalous dimension, respectively, and $\beta_0$ is the one-loop coefficient of the QCD $\beta$-function. All three are collected in appendix~\ref{app:anomalous-dimensions}.

To extract the dipole contribution to the anomalous dimension, we start from the two-dimensional TMD coefficients $f_X^{ij,\mathrm{2d}}$ of section~\ref{sec:two-dimensional-dipoles} and appendix~\ref{app:dipoles-2d}, with $X=1,A,f$.
The logarithms $L_b$ and $L_r$ are defined in eq.~\eqref{eq:appendix-dipole-logs}.
Using the limit prescription of eq.~\eqref{eq:two-dimensional-projection}, we define $m_{ij}\equiv\lim_{\alpha\to0^+}\ln\rho_{ij}$.
At fixed angles satisfying $\cos(\phi_b-\phi_j)\ne0$ for $j=3,4$, we have
\begin{align}
 m_{12}&=L_r, \qquad  m_{34} = \ln{\rho_{34}^{(0)}} =\ln{\frac{\cosh^2[(\eta_3-\eta_4)/2]}{\cos^2\phi_b}}, \nonumber\\
 m_{ij}&=\frac{L_r}{2}-\sigma_i\eta_j-\ln[-2\ii\cos(\phi_b-\phi_j)],
 \quad i=1,2,\ j=3,4,
 \label{eq:rg-measurement-logs-2d}
\end{align}
where $(\sigma_1,\sigma_2)=(+1,-1)$ and $(\phi_3,\phi_4)=(0,\pi)$.
The renormalized one-loop coefficients are $f_1^{ij,\mathrm{2d}}=2L_b^2-4L_bm_{ij}+c_{ij}$, with the constant terms defined as
\begin{align*}
 c_{12}&=c_{ij}=-\frac{\pi^2}{3},
 \qquad i=1,2,\quad j=3,4,\\
 c_{34}&=\frac{\pi^2}{3}
 +2\ln^2\rho_{34}^{(0)}
 +4\operatorname{Li}_2(1-\rho_{34}^{(0)}).
\end{align*}
For $\ell_{ij}$ defined in eq.~\eqref{eq:nonbacktoback-replacement}, we have $\lim_{\alpha\to0^+}\ell_{ij}=L_b-m_{ij}$.
Using this relation, we expand eq.~\eqref{eq:exclusive-dipole-rg} to leading power in $\alpha$ and sum over the dipoles with their color factors, which gives
\begin{equation}
 \frac{\dd}{\dd\ln\mu}\bm S_{\rm dip}(\bm b_T)
 =2\gamma_{\rm cusp}(\as)
   \sum_{i<j}\bigl(-\mathbf{T}_i\!\cdot\!\mathbf{T}_j\bigr)(L_b-m_{ij})
  -C_H\gamma^s(\as)\bm1+\mathcal O(\as^3),
 \label{eq:rg-dipole-mu-2d}
\end{equation}
where $C_H=\sum_i C_i$.
The cusp and non-cusp soft anomalous dimensions, $\gamma_{\rm cusp}$ and $\gamma^s$, are the same for the one- and two-dimensional measurements and are given in appendix~\ref{app:anomalous-dimensions}.

To separate the color mixing contributions from the diagonal terms, we use the Born kinematic relations of section~\ref{sec:born-kinematics} in the hadronic frame, with the Wilson-line directions normalized to $n_i^0=1$:
\[
 \ln\frac{n_1\cdot n_j}{2}=-\eta_j-\ln(2\cosh\eta_j),
 \qquad \ln\frac{n_2\cdot n_j}{2}=\eta_j-\ln(2\cosh\eta_j),
\]
and, on the branch prescribed in eq.~\eqref{eq:beam-jet-log-branch}, 
\[
 \ln\frac{n_3\cdot n_4}{2} = \sum_{j=3,4}\left\{\ln[-2\ii\cos(\phi_b-\phi_j)] - \ln{(2\cosh\eta_j)}\right\} +\ln\rho_{34}^{(0)}.
\]
Color conservation further gives
\[
 \sum_{i<j}\bigl(-\mathbf{T}_i\!\cdot\!\mathbf{T}_j\bigr)=\frac{C_H}{2}\bm1,
 \qquad
 -\mathbf{T}_1\!\cdot\!\mathbf{T}_2
 -\frac12 \left(\mathbf{T}_1 + \mathbf{T}_2\right)\cdot\left(\mathbf{T}_3 + \mathbf{T}_4\right)
 =\frac{C_1+C_2}{2}\bm1.
\]
Combining these kinematic and color-space identities, we write the anomalous dimension of the dipole exponent as
\begin{align}
 \bm\Gamma_{\mu,\rm dip}^{\rm 2d}(\bm b_T)
 \equiv{}&\frac12\frac{\dd}{\dd\ln\mu}\bm S_{\rm dip}(\bm b_T)\nonumber\\
 ={}&\gamma_{\rm cusp}(\as)\sum_{i<j}\mathbf{T}_i\!\cdot\!\mathbf{T}_j
       \ln\frac{n_i\cdot n_j}{2}-\frac{C_H}{2}\gamma^s(\as)\bm1+\gamma_{\rm cusp}(\as)\bigg[\frac{C_H}{2}L_b-\frac{C_1+C_2}{2}L_r\nonumber\\
 &\quad+\sum_{j=3,4}C_j\bigl(\ln[-2\ii\cos(\phi_b-\phi_j)]-\ln(2\cosh\eta_j)\bigr)
  \bigg]\bm1+\mathcal O(\as^3).
 \label{eq:rg-dipole-mu-color-sum-2d}
\end{align}
The angular logarithms $\ln[-2\ii\cos(\phi_b-\phi_j)]$ make the diagonal term complex in general.
Reversing $\bm b_T$, or equivalently shifting $\phi_b\to\phi_b+\pi$, takes the complex conjugate of the measurement phases.
The anomalous dimension in eq.~\eqref{eq:rg-dipole-mu-color-sum-2d} therefore satisfies $[\bm\Gamma_{\mu,\rm dip}^{\rm 2d}(-\bm b_T)]^\dagger=\bm\Gamma_{\mu,\rm dip}^{\rm 2d}(\bm b_T)$, which replaces the usual Hermiticity condition at fixed $\bm b_T$.
Consequently, the exponentiated dipole contribution obeys the RG equation through NNLO,
\begin{align}
 \frac{\dd}{\dd\ln\mu}\exp\!\bigl[\bm S_{\rm dip}(\bm b_T)\bigr]
 ={}&[\bm\Gamma_{\mu,\rm dip}^{\rm 2d}(-\bm b_T)]^\dagger\exp\!\bigl[\bm S_{\rm dip}(\bm b_T)\bigr]\nonumber\\
 &+\exp\!\bigl[\bm S_{\rm dip}(\bm b_T)\bigr]\bm\Gamma_{\mu,\rm dip}^{\rm 2d}(\bm b_T)
 +\mathcal O(\as^3).
 \label{eq:rg-dipole-matrix-2d}
\end{align}

Since only the beam-beam and beam-jet coefficients depend on $L_r$, the derivative with respect to the rapidity scale gives
\begin{equation}
 \frac{\dd}{\dd\ln\nu}\bm S_{\rm dip}(\bm b_T)
 =(C_1+C_2)K_\nu(L_b,\as)\bm1.
 \label{eq:rg-dipole-nu-2d}
\end{equation}
As a consistency check of the $\mu$ and $\nu$ evolution, we verify that the two scale derivatives commute:
\begin{align}
 \frac{\dd}{\dd\ln\mu}\frac{\dd}{\dd\ln\nu}\bm S_{\rm dip}(\bm b_T)
 &=\frac{\dd}{\dd\ln\nu}\frac{\dd}{\dd\ln\mu}\bm S_{\rm dip}(\bm b_T)\nonumber\\
 &=-2(C_1+C_2)\gamma_{\rm cusp}(\as)\bm1+\mathcal O(\as^3).
 \label{eq:rg-dipole-integrability-2d}
\end{align}

We define $\sigma_{ij}=1$ when legs $i$ and $j$ are either both incoming or both outgoing, and $\sigma_{ij}=-1$ otherwise.
Analytic continuation to a timelike invariant $s>0$ gives $\ln[(-s-\ii0)/\mu^2]=\ln(s/\mu^2)-\ii\pi$.
The dipole logarithms therefore generate the measurement-independent anti-Hermitian contribution, labeled $\mathrm G$~\cite{Becher:2009cu},
\begin{equation}
\bm\Gamma_{\mu,\mathrm G} = -\ii \pi \sum_{i<j}\mathbf{T}_i\!\cdot\!\mathbf{T}_j\,
 \gamma_{\rm cusp}(\as) \frac{1+\sigma_{ij}}{2}
= -\ii \pi \gamma_{\rm cusp}(\as) \left( \mathbf{T}_1\!\cdot\!\mathbf{T}_2 + \mathbf{T}_3\!\cdot\!\mathbf{T}_4 \right).
 \label{eq:soft-glauber-contribution}
\end{equation}
This contribution is common to both TMD measurements, and corresponds to the $-\ii0$ prescription in eq.~\eqref{eq:soft-anomalous-dimension-1d}.
The measurement-dependent imaginary terms in eq.~\eqref{eq:rg-dipole-mu-color-sum-2d} are likewise anti-Hermitian at fixed $\bm b_T$, so this property alone does not distinguish these two contributions.

For lightlike Wilson lines, the anomalous dimension has a pure dipole color structure through two loops~\cite{Aybat:2006mz,Becher:2009cu,Gardi:2009qi}.
Combining eqs.~\eqref{eq:rg-dipole-mu-color-sum-2d} and \eqref{eq:soft-glauber-contribution} gives the full soft anomalous dimension,
\begin{equation}
 \bm\Gamma_\mu^{\rm 2d}(\bm b_T)
 =\bm\Gamma_{\mu,\rm dip}^{\rm 2d}(\bm b_T)
   +\bm\Gamma_{\mu,\mathrm G}+\mathcal O(\as^3).
 \label{eq:soft-gamma-2d-fixed-angle}
\end{equation}
Since $\bm\Gamma_{\mu,\mathrm G}$ is independent of $\bm b_T$ and anti-Hermitian, it changes sign under the combined reversal $\bm b_T \to -\bm b_T$ and Hermitian adjoint, so that $[\bm\Gamma_\mu^{\rm 2d}(-\bm b_T)]^\dagger=\bm\Gamma_{\mu,\rm dip}^{\rm 2d}(\bm b_T)-\bm\Gamma_{\mu,\mathrm G}$.
At NLO, $\bm\Gamma_{\mu,\mathrm G}$ cancels between the two terms on the right-hand side of eq.~\eqref{eq:soft-rg-2d-fixed-angle}, since the tree-level soft function is the identity matrix in color space.
Consequently, $\bm\Gamma_{\mu,\mathrm G}$ cannot be determined from the scale derivative of the one-loop soft function alone.
At NNLO, its commutator with the one-loop soft function generates the tripole RG equation presented in the following subsection.

\subsection{Tripole renormalization}%
\label{sec:renormalization-2d-tripole}

The commutator of $\bm\Gamma_{\mu,\mathrm G}$ with the one-loop soft function fixes the renormalization-scale dependence of the connected tripole contribution, while the counterterm subtraction determines its scale-independent constant term.
Here and below, $\{\ldots\}_{\rm tri}$ denotes the contribution proportional to $\ii f^{abc}\mathbf{T}_1^a\mathbf{T}_2^b\mathbf{T}_3^c$, including the color factor itself.

We expand $\bm Z=\bm1+\as\bm Z^{(1)}+\as^2\bm Z^{(2)}+\mathcal O(\as^3)$.
Following the convention of eq.~\eqref{eq:bare-expansion}, we denote the bare one- and two-loop coefficients by $\bm S_{\rm bare}^{\mathrm{2d},(1)}$ and $\bm S_{\rm bare}^{\mathrm{2d},(2)}$, respectively.
The one-loop counterterm corresponding to eq.~\eqref{eq:soft-gamma-2d-fixed-angle} is
\begin{equation}
 \bm Z^{(1)}(\bm b_T)
 =-\sum_{i<j}\mathbf{T}_i\!\cdot\!\mathbf{T}_j
   \left[\frac{2}{\epsilon^2}+\frac{2}{\epsilon}(L_b-m_{ij})\right]
   +\bm Z_{\mathrm G}^{(1)},
 \label{eq:tripole-one-loop-counterterm-2d}
\end{equation}
where
\begin{equation}
 \bm Z_{\mathrm G}^{(1)}
 =-\frac{2\ii\pi}{\epsilon}
 \bigl(\mathbf{T}_1\!\cdot\!\mathbf{T}_2
       +\mathbf{T}_3\!\cdot\!\mathbf{T}_4\bigr).
 \label{eq:tripole-glauber-counterterm}
\end{equation}
The logarithms $m_{ij}$ satisfy $m_{ij}(-\bm b_T)^*=m_{ij}(\bm b_T)$, and hence
\begin{equation}
 [\bm Z^{(1)}(-\bm b_T)]^\dagger
 =\bm Z^{(1)}(\bm b_T)-2\bm Z_{\mathrm G}^{(1)}.
 \label{eq:tripole-counterterm-conjugation-2d}
\end{equation}
The combined transverse reversal and Hermitian adjoint leave the first term in eq.~\eqref{eq:tripole-one-loop-counterterm-2d} unchanged and reverse the sign of $\bm Z_{\mathrm G}^{(1)}$.

Expanding eq.~\eqref{eq:soft-renormalization-2d} through $\as^2$ and expressing the bare coupling in terms of $\as(\mu)$ gives
\begin{align} \label{eq:tripole-renormalization-expansion-2d}
 \bm S^{\mathrm{2d},(2)}(\bm b_T)
 ={}&\bm S_{\rm bare}^{\mathrm{2d},(2)}(\bm b_T)
 -\frac{\beta_0}{\epsilon}\bm S_{\rm bare}^{\mathrm{2d},(1)}(\bm b_T) +[\bm Z^{(1)}(-\bm b_T)]^\dagger\bm Z^{(1)}(\bm b_T) \nonumber\\
 &+\bigl\{[\bm Z^{(1)}(-\bm b_T)]^\dagger\bigr\}^{2}
  +[\bm Z^{(1)}(\bm b_T)]^2
  -[\bm Z^{(2)}(-\bm b_T)]^\dagger-\bm Z^{(2)}(\bm b_T)\nonumber\\
 &-[\bm Z^{(1)}(-\bm b_T)]^\dagger\bm S_{\rm bare}^{\mathrm{2d},(1)}(\bm b_T)
  -\bm S_{\rm bare}^{\mathrm{2d},(1)}(\bm b_T)\bm Z^{(1)}(\bm b_T).
\end{align}
Since $\ln\bm Z$ has a pure dipole color structure through two loops~\cite{Becher:2009cu}, the two-loop and squared one-loop counterterms contain only dipole operators and their anticommutators, whose tripole projections vanish.
The coupling counterterm $-\beta_0\bm S_{\rm bare}^{\mathrm{2d},(1)}(\bm b_T)/\epsilon$ also has a pure dipole color structure and does not contribute.
The tripole projection then gives
\begin{align}
 \bm S_{\rm tri}^{\mathrm{2d},(2)}(\bm b_T)
 =\bigl\{&\bm S_{\rm bare}^{\mathrm{2d},(2)}(\bm b_T)
 -[\bm Z^{(1)}(-\bm b_T)]^\dagger\bm S_{\rm bare}^{\mathrm{2d},(1)}(\bm b_T)\nonumber\\
 &-\bm S_{\rm bare}^{\mathrm{2d},(1)}(\bm b_T)\bm Z^{(1)}(\bm b_T)
 +[\bm Z^{(1)}(-\bm b_T)]^\dagger\bm Z^{(1)}(\bm b_T)\bigr\}_{\rm tri}.
 \label{eq:tripole-renormalization-projection-2d}
\end{align}
The counterterms in this projection reduce to commutators of one-loop dipole operators, as in the renormalization of the $N$-jettiness soft function~\cite{Buonocore:2026yai}.
The $1/\epsilon$ pole in $\bm Z_{\mathrm G}^{(1)}$ requires the bare one-loop soft function through $\mathcal O(\epsilon)$.
We write $\bm S_{\rm bare}^{\mathrm{2d},(1)}=-\sum_{i<j}\mathbf{T}_i\!\cdot\!\mathbf{T}_j f_{1,\rm bare}^{ij,\mathrm{2d}}$.
Expanding the one-loop result of ref.~\cite{Li:2011zp} in the beam-jet kinematics of eq.~\eqref{eq:beam-jet-regulated-invariants}, we obtain
\begin{align}
 f_{1,\rm bare}^{ij,\mathrm{2d}}
 ={}&\frac{4}{\epsilon^2}+\frac{4(L_b-m_{ij})}{\epsilon}
 +2L_b^2-4L_bm_{ij}-\frac{\pi^2}{3}
 \label{eq:tripole-bare-one-loop-2d}\\
 &+\epsilon\left[\frac23L_b^3-2L_b^2m_{ij}
 -\frac{\pi^2}{3}(L_b+m_{ij})-\frac83\zeta_3\right]
 +\mathcal O(\epsilon^2),\qquad i=1,2,\quad j=3,4.\nonumber
\end{align}
The beam-beam and jet-jet dipoles commute with $\bm Z_{\mathrm G}^{(1)}$, while the beam-jet commutator selects
\[
 m_{13}-m_{14}-m_{23}+m_{24}
 =2(\eta_4-\eta_3)=2\ln\frac{\hat t}{\hat u}.
\]
The rapidity logarithm and azimuthal dependence therefore cancel in this projection.
For the color algebra, we use $[\mathbf{T}_1\!\cdot\!\mathbf{T}_2,\mathbf{T}_1\!\cdot\!\mathbf{T}_3]=\ii f^{abc}\mathbf{T}_1^a\mathbf{T}_2^b\mathbf{T}_3^c$ together with the color-conservation identity
\begin{equation}
 \mathbf{T}_3\!\cdot\!\mathbf{T}_4-\mathbf{T}_1\!\cdot\!\mathbf{T}_2
 =\frac{C_1+C_2-C_3-C_4}{2}\bm1.
 \label{eq:tripole-same-orientation-identity}
\end{equation}
These identities show that the beam-beam and jet-jet dipoles contribute equally to the commutator,
\begin{align}
 &\left[\mathbf{T}_1\!\cdot\!\mathbf{T}_2
          +\mathbf{T}_3\!\cdot\!\mathbf{T}_4,\,
       \sum_{i<j}\mathbf{T}_i\!\cdot\!\mathbf{T}_j
          \ln\frac{n_i\cdot n_j}{2}\right]\nonumber\\
=&\,2\ii f^{abc}\mathbf{T}_1^a\mathbf{T}_2^b\mathbf{T}_3^c\ln\frac{(n_1\cdot n_3)(n_2\cdot n_4)}
                              {(n_1\cdot n_4)(n_2\cdot n_3)}
=4\ii f^{abc}\mathbf{T}_1^a\mathbf{T}_2^b\mathbf{T}_3^c\ln\frac{\hat t}{\hat u}.
 \label{eq:tripole-rg-commutator}
\end{align}

Combining these color and kinematic relations gives the mixed and quadratic counterterms,
\begin{align}
 &\bigl\{[\bm Z^{(1)}(-\bm b_T)]^\dagger\bm S_{\rm bare}^{\mathrm{2d},(1)}(\bm b_T)
       +\bm S_{\rm bare}^{\mathrm{2d},(1)}(\bm b_T)\bm Z^{(1)}(\bm b_T)\bigr\}_{\rm tri}
 \nonumber\\
 &\qquad=\bigl[\bm S_{\rm bare}^{\mathrm{2d},(1)}(\bm b_T),\bm Z_{\mathrm G}^{(1)}\bigr]\nonumber\\
 &\qquad=-\frac{8\pi}{3}f^{abc}\mathbf{T}_1^a\mathbf{T}_2^b\mathbf{T}_3^c\ln\frac{\hat t}{\hat u}
 \left[\frac{12}{\epsilon^2}+\frac{12L_b}{\epsilon}
       +6L_b^2+\pi^2\right]+\mathcal O(\epsilon),
 \label{eq:tripole-mixed-counterterm-2d}\\
 &\bigl\{[\bm Z^{(1)}(-\bm b_T)]^\dagger\bm Z^{(1)}(\bm b_T)\bigr\}_{\rm tri}
 =-\frac{16\pi}{\epsilon^2}f^{abc}\mathbf{T}_1^a\mathbf{T}_2^b\mathbf{T}_3^c\ln\frac{\hat t}{\hat u}.
 \label{eq:tripole-quadratic-counterterm-2d}
\end{align}
After expanding $e^{2\epsilon L_b}$ in the bare coefficient of eq.~\eqref{eq:tripole-2d}, the subtraction in eq.~\eqref{eq:tripole-renormalization-projection-2d} cancels the double and single poles and leaves
\begin{equation}
 \bm S_{\rm tri}^{\mathrm{2d},(2)}(\bm b_T)
 =-16\pi f^{abc}\mathbf{T}_1^a\mathbf{T}_2^b\mathbf{T}_3^c\ln\frac{\hat t}{\hat u}
 \left[L_b^2+\operatorname{Li}_2(1-\chi)-\frac{\pi^2}{6}\right],
 \label{eq:tripole-renormalized-2d}
\end{equation}
where $\chi=\sin^2\theta\cos^2\phi_b$ in the partonic center-of-mass frame.
The angular term is independent of $\mu$ and $\nu$ and vanishes at $\chi=0$.
In the one-dimensional limit $\phi_b=\pi/2$, where $\chi=0$ and $b_y=b_T$, eq.~\eqref{eq:tripole-renormalized-2d} reproduces the one-dimensional coefficient in eq.~\eqref{eq:tripole-renormalized-1d} of appendix~\ref{app:renormalization-1d-tripole}.
This limit is continuous for the summed tripole, although the individual fixed-angle dipole expansions in eqs.~\eqref{eq:beam-jet-leading-logs} and~\eqref{eq:jet-jet-invariants} are nonuniform there.

To verify that eq.~\eqref{eq:tripole-renormalized-2d} satisfies the RG equation~\eqref{eq:soft-rg-2d-fixed-angle}, we use the one-loop coefficient of $\bm\Gamma_{\mu,\mathrm G}$,
\begin{equation}
 \bm\Gamma_{\mu,\mathrm G}^{(1)}
 =-4\ii\pi\bigl(\mathbf{T}_1\!\cdot\!\mathbf{T}_2
                 +\mathbf{T}_3\!\cdot\!\mathbf{T}_4\bigr).
 \label{eq:tripole-rg-glauber-gamma}
\end{equation}
Expanding eq.~\eqref{eq:soft-rg-2d-fixed-angle} to order $\as^2$ and projecting onto the tripole color tensor gives
\begin{align}
 \frac{\dd}{\dd\ln\mu}\bm S_{\rm tri}^{\mathrm{2d},(2)}(\bm b_T)
 &=\bigl[\bm S^{\mathrm{2d},(1)}(\bm b_T),\bm\Gamma_{\mu,\mathrm G}^{(1)}\bigr]\nonumber\\
 &=-16\ii\pi L_{b}
 \left[\sum_{i<j}\mathbf{T}_i\!\cdot\!\mathbf{T}_j
       \ln\frac{n_i\cdot n_j}{2},\, \mathbf{T}_1\!\cdot\!\mathbf{T}_2
       +\mathbf{T}_3\!\cdot\!\mathbf{T}_4\right]\nonumber\\
 &=-64\pi f^{abc}\mathbf{T}_1^a\mathbf{T}_2^b\mathbf{T}_3^c\ln\frac{\hat t}{\hat u}\,L_b.
 \label{eq:tripole-rg-2d-derivative}
\end{align}
Only the part proportional to $\ln(n_i\cdot n_j/2)$ in the one-loop dipole sum contributes to this commutator because the remaining terms in the one-loop soft function commute with $\bm\Gamma_{\mu,\mathrm G}^{(1)}$.
The last equality follows from eq.~\eqref{eq:tripole-rg-commutator}. The commutator therefore generates the tripole scale dependence through NNLO without requiring a tripole color structure in the anomalous dimension.

Differentiating eq.~\eqref{eq:tripole-renormalized-2d} with respect to $\ln\mu$ reproduces eq.~\eqref{eq:tripole-rg-2d-derivative}.
The RG equation thus fixes the coefficient of $L_b^2$, while the mixed counterterm in eq.~\eqref{eq:tripole-mixed-counterterm-2d} determines the constant $-\pi^2/6$ in the square brackets of eq.~\eqref{eq:tripole-renormalized-2d}.
The renormalized tripole coefficient is independent of $\nu$, consistent with the color-diagonal rapidity evolution in eq.~\eqref{eq:soft-rapidity-rg-2d}.

\section{Conclusions}%
\label{sec:conclusions}

We have calculated the fully differential and the one- and two-dimensional TMD soft functions for dijet production in proton-proton collisions up to NNLO.
All three soft functions are defined in terms of the same correlator of four lightlike Wilson lines.
We obtain the bare exclusive tripole contribution in terms of GPLs for timelike measurements.
The TMD tripoles are calculated directly with the exponential rapidity regulator and given in eqs.~\eqref{eq:tripole-1d} and~\eqref{eq:tripole-2d}.

The dipole contributions for all three measurements follow from the same functions $g_X(\ell_{ij},\rho_{ij})$.
Up to NNLO, the dependence of the one-dimensional TMD dipoles on non-back-to-back kinematics is entirely captured by a shift of the rapidity logarithm.
The two-dimensional measurement introduces azimuthal dependence and changes the small-$\alpha$ scaling of the beam-jet and jet-jet variables $\rho_{ij}$, leading to a different pattern of rapidity divergences.
For the beam-jet and jet-jet dipoles, the one-dimensional result is recovered only by setting $\phi_b=\pi/2$ before expanding in $\alpha$.
The TMD tripoles contain no rapidity logarithms through NNLO.
In two dimensions, each of the two tripoles involving both jets contains a finite, azimuth-dependent dilogarithm.
Both the bare and renormalized summed tripole coefficients reduce to their one-dimensional counterparts when the impact parameter is normal to the Born scattering plane. For the one-dimensional measurement, the scale-independent constant vanishes, as derived in appendix~\ref{app:renormalization-1d-tripole}. As a consistency check, we verify that the renormalized TMD soft functions satisfy the RG and RRG equations up to NNLO.

In the small-$R$ and back-to-back limits of section~\ref{sec:definitions}, these global soft functions are universal to the leading-power factorization formulas for WTA and standard jets.
Our results provide the two-loop global soft functions needed for N$^3$LL resummation of the dijet azimuthal decorrelation and transverse momentum imbalance at the LHC.
In WTA-based $q_T$ slicing, the imaginary two-loop tripole can contribute to the below-cut cross section at N$^3$LO through its contraction with the one-loop hard function.

\acknowledgments%
R.J.F., D.Y.S. and Y.X.S. are supported by the National Natural Science Foundation of China under Grant No.~12675099, No.~12690091, No.~12275052, No.~12147101, No.~12547102, No.~12647103, and the Innovation Program for Quantum Science and Technology under Grant No. 2024ZD0300101. Z.L.L. is supported by the Institute of High Energy Physics (IHEP, CAS) under Grant No.~E35159U1.
We used ChatGPT and Codex (OpenAI) to help edit the manuscript and organize the ancillary materials.

\appendix

\section{Two-dimensional TMD dipole coefficients}%
\label{app:dipoles-2d}

The two-dimensional TMD dipole coefficients follow from the renormalized exclusive coefficients $g_X(\ell,\rho)$ of ref.~\cite{Li:2011zp}, which enter the exponent in eq.~\eqref{eq:dipole-exponent-normalization}:
\begin{equation}
 g_1(\ell,\rho)=4\left[
 \frac{\ell^2}{2}+\frac{\pi^2}{12}+\operatorname{Li}_2(1-\rho)
 \right],
 \label{eq:universal-f1}
\end{equation}
\begin{align}
 g_A(\ell,\rho)=16\Bigg[&\frac{11\ell^3}{72}
 +\left(\frac{67}{72}-\frac{\pi^2}{24}\right)\ell^2
 +\ell\left(\frac{101}{54}-\frac{7\zeta_3}{4}
 +\frac{11}{12}\operatorname{Li}_2(1-\rho)\right)\nonumber\\
 &+\frac{607}{324}+\frac{67\pi^2}{864}-\frac{11\zeta_3}{72}
 -\frac{\pi^4}{48}
 +\left(\frac{67}{36}-\frac{\pi^2}{12}\right)
  \operatorname{Li}_2(1-\rho) +\frac{11}{12}\operatorname{Li}_3(1-\rho)\nonumber\\
 &-\frac12\operatorname{Li}_4(1-\rho)
 -\frac{11}{12}S_{1,2}(1-\rho) -S_{1,3}(1-\rho)-\frac14\operatorname{Li}_2^2(1-\rho)\Bigg],
 \label{eq:universal-fA}
\end{align}
and
\begin{align}
 g_f(\ell,\rho)=32\Bigg[&-\frac{\ell^3}{36}-\frac{5\ell^2}{36}
 -\ell\left(\frac7{27}+\frac16\operatorname{Li}_2(1-\rho)\right)
 -\frac{41}{162}-\frac{5\pi^2}{432}+\frac{\zeta_3}{36}\nonumber\\
 &-\frac5{18}\operatorname{Li}_2(1-\rho)
 -\frac16\operatorname{Li}_3(1-\rho)
 +\frac16 S_{1,2}(1-\rho)\Bigg].
 \label{eq:universal-ff}
\end{align}
Here $S_{n,p}$ denotes the Nielsen generalized polylogarithm.
For the dipole $(ij)$, we set $\rho=\rho_{ij}$ and $\ell=\ell_{ij}$, where $\rho_{ij}$ is defined in eq.~\eqref{eq:rho-definition} and
\begin{equation}
 \ell_{ij}
 =\ln\!\left[-\frac{\mu^2e^{2\gamma_E}(n_i\cdot b)(n_j\cdot b)}{2\,n_i\cdot n_j}\right]
 =\ln\!\left(-\frac{b^2\mu^2e^{2\gamma_E}}{4\rho_{ij}}\right).
 \label{eq:nonbacktoback-replacement}
\end{equation}
For real timelike $b^\mu=\lambda\eta^\mu$, the prescription $\lambda\to\lambda-\ii0$ in eq.~\eqref{eq:radial-transform} gives $\ell_{ij}=2L_\eta-\ln\rho_{ij}$.

The exclusive dipole coefficients satisfy the RG equation~\cite{Mantry:2009qz}
\begin{equation}
 \begin{aligned}
 &\frac{\dd}{\dd\ln\mu}\Bigl\{
 \as g_1(\ell,\rho)
 +\as^2\bigl[C_Ag_A(\ell,\rho)+T_{F}n_fg_f(\ell,\rho)\bigr]\Bigr\}
 \\
 &\qquad=2\gamma_{\rm cusp}(\as)\ell
 -2\gamma^s(\as)+\mathcal O(\as^3).
 \end{aligned}
 \label{eq:exclusive-dipole-rg}
\end{equation}
The derivative uses $\dd\ell/\dd\ln\mu=2$, $\dd\rho/\dd\ln\mu=0$, and $\dd\as/\dd\ln\mu=-2\beta_0\as^2+\mathcal O(\as^3)$, with the anomalous dimensions of appendix~\ref{app:anomalous-dimensions}.
The identity holds for arbitrary $\rho$.

We now derive the two-dimensional TMD coefficients from $g_X$ for the beam-beam, beam-jet and jet-jet dipoles in turn.
At NLO, we reproduce the renormalized soft function obtained from the bare results in appendix~A of ref.~\cite{Fu:2026nkd}.
The corresponding bare one-loop coefficients enter the counterterm subtraction in section~\ref{sec:renormalization-2d-tripole}.

\subsection{Beam-beam dipole}%
\label{app:dipoles-2d-beam-beam}

For the beam-beam dipole, keeping the rapidity regulator $\alpha$ in eq.~\eqref{eq:rapidity-regulator} finite gives
\begin{equation}
 \rho_{12}=1+\frac1{\alpha^2},\qquad
 \ell_{12}=L_b+2\ln\alpha=L_b-L_r.
 \label{eq:bb-regulated-invariants}
\end{equation}
Since $\rho_{12}\to\infty$ as $\alpha\to0^+$, we define the back-to-back TMD coefficients through the large-$\rho$ expansion
\begin{equation}
 f_X^{12}(\ell+\ln\rho,\ln\rho)
 =\lim_{\rho\to\infty}g_X(\ell,\rho),\qquad X=1,A,f.
 \label{eq:exclusive-large-rho}
\end{equation}
As in eq.~\eqref{eq:two-dimensional-projection}, we drop only terms that vanish as $\rho\to\infty$.
For $\ell=\ell_{12}$ and $\rho=\rho_{12}$, the arguments of $f_X^{12}$ reduce to $L_b$ and $L_r$ at leading power.
For example,
\begin{equation}
 \operatorname{Li}_2(1-\rho_{12})
 =-\frac12L_r^2-\frac{\pi^2}{6}+\mathcal O(\alpha^2).
\end{equation}

We recover the renormalized back-to-back TMD soft function through NNLO~\cite{Li:2016ctv},
\begin{align}
 S_\perp={}&1+\as C_a f_1^{12}(L_b,L_r)+\as^2 S_\perp^{(2)}+\mathcal O(\as^3),
 \label{eq:bb-full-soft}\\
 S_\perp^{(2)}={}&\frac{C_a^2}{2}
 {\left[f_1^{12}(L_b,L_r)\right]}^2+C_{a}C_A f_A^{12}(L_b,L_r)+C_{a}T_{F}n_f f_f^{12}(L_b,L_r),
 \label{eq:bb-full-nnlo}
\end{align}
where $C_a=C_F$ or $C_A$ for quark--antiquark or gluon--gluon dipoles, respectively.
The connected coefficients $f_X^{12}$ entering the exponent in eq.~\eqref{eq:dipole-exponent-normalization} are~\cite{Li:2016ctv}
\begin{equation}
 f_1^{12}(L_b,L_r)=2L_b(L_b-2L_r)-\frac{\pi^2}{3},
 \label{eq:bb-f1}
\end{equation}
\begin{align}
 f_A^{12}(L_b,L_r)={}&\frac{22}{9}L_b^2(L_b-3L_r)
 +\left(\frac{134}{9}-\frac{2\pi^2}{3}\right)L_b(L_b-2L_r)
 -\frac{22\pi^2}{9}L_b\nonumber\\
 &+\left(\frac{808}{27}-28\zeta_3\right)(L_b-L_r)
 +\frac{2428}{81}-\frac{67\pi^2}{18}
 -\frac{154}{9}\zeta_3+\frac{\pi^4}{9},
 \label{eq:bb-fA}
\end{align}
and
\begin{align}
 f_f^{12}(L_b,L_r)={}&-\frac89L_b^2(L_b-3L_r)-\frac{40}{9}L_b(L_b-2L_r)
 -\frac{224}{27}(L_b-L_r)\nonumber\\
 &+\frac{8\pi^2}{9}L_b-\frac{656}{81}
 +\frac{10\pi^2}{9}+\frac{56}{9}\zeta_3.
 \label{eq:bb-ff}
\end{align}
By rotational invariance, the same functions describe the one-dimensional beam-beam dipole after replacing $(L_b,L_r)$ by $(L_{b_y},L_{r_y})$.
The remaining one-dimensional dipoles follow from the rapidity-logarithm shift in eq.~\eqref{eq:dipole-shift}.

\subsection{Beam-jet dipoles}%
\label{app:dipoles-2d-beam-jet}

With the regulated separation $b^\mu$ of eq.~\eqref{eq:rapidity-regulator}, the beam-jet invariants for $i=1,2$ and $j=3,4$ are
\begin{align}
 \rho_{ij}=-\frac{1+\alpha^2}
 {2\ii\alpha e^{\sigma_i\eta_j}[\ii\alpha\cosh\eta_j+\cos(\phi_b-\phi_j)]},\quad
 \ell_{ij}=L_b+\ln\!\left(\frac{1+\alpha^2}{\rho_{ij}}\right),
 \label{eq:beam-jet-regulated-invariants}
\end{align}
where $\sigma_i$ specifies the beam direction and $\phi_j$ denotes the jet azimuth, with
\begin{equation}
 \sigma_i=\operatorname{sgn}(n_{i,z}),\quad (\sigma_1,\sigma_2)=(+1,-1),
 \qquad
 (\phi_3,\phi_4)=(0,\pi).
 \label{eq:beam-jet-signs}
\end{equation}
For fixed $\eta_j$ and $\cos(\phi_b-\phi_j)\ne0$, the $\alpha\to0^+$ expansion, with $\ln\alpha=-L_r/2$, gives
\begin{align}
 \ell_{ij}&=L_b-\frac{L_r}{2}+\sigma_i\eta_j
 +\ln[-2\ii\cos(\phi_b-\phi_j)]+\mathcal O(\alpha),\nonumber\\
 \ln\rho_{ij}&=\frac{L_r}{2}-\sigma_i\eta_j
 -\ln[-2\ii\cos(\phi_b-\phi_j)]+\mathcal O(\alpha).
 \label{eq:beam-jet-leading-logs}
\end{align}
Using eq.~\eqref{eq:exclusive-large-rho} with $\ell_{ij}+\ln\rho_{ij}=L_b+\mathcal{O}(\alpha)$ and eq.~\eqref{eq:beam-jet-leading-logs}, we obtain the beam-jet coefficients
\begin{equation}
 f_X^{ij,\mathrm{2d}}=f_X^{12}\!\left(
 L_b,\frac{L_r}{2}-\sigma_i\eta_j-\ln[-2\ii\cos(\phi_b-\phi_j)]
 \right).
 \label{eq:beam-jet-shift}
\end{equation}
At NLO this gives
\begin{equation}
 f_1^{ij,\mathrm{2d}}=2L_b(L_b-L_r)
 +4L_b\bigl[\sigma_i\eta_j+\ln[-2\ii\cos(\phi_b-\phi_j)]\bigr]
 -\frac{\pi^2}{3}.
 \label{eq:bj-f1}
\end{equation}
On the principal branch, 
\begin{equation}
 \ln[-2\ii\cos(\phi_b-\phi_j)]
 =\ln[2|\cos(\phi_b-\phi_j)|]
 -\frac{\ii\pi}{2}\operatorname{sgn}[\cos(\phi_b-\phi_j)].
 \label{eq:beam-jet-log-branch}
\end{equation}

\subsection{Jet-jet dipole}%
\label{app:dipoles-2d-jet-jet}

From the Born kinematics of eq.~\eqref{eq:hadronic-outgoing-momenta}, 
\begin{align}
 \rho_{34}=-\frac{(1+\alpha^2)\cosh^2[(\eta_3-\eta_4)/2]}
 {(\ii\alpha\cosh\eta_3+\cos\phi_b)
  (\ii\alpha\cosh\eta_4-\cos\phi_b)},\quad
 \ell_{34}=L_b+\ln\!\left(\frac{1+\alpha^2}{\rho_{34}}\right).
 \label{eq:jet-jet-regulated-invariants}
\end{align}
For fixed $\cos\phi_b\ne0$, the variables approach finite limits as $\alpha\to0^+$:
\begin{equation}
 \rho_{34}^{(0)}=\frac{\cosh^2[(\eta_3-\eta_4)/2]}{\cos^2\phi_b},\qquad
 \ell_{34}^{(0)}=L_b-\ln\rho_{34}^{(0)}.
 \label{eq:jet-jet-invariants}
\end{equation}
The jet-jet coefficients follow from evaluating $g_X$ at these values:
\begin{equation}
 f_X^{34,\mathrm{2d}}=g_X\!\left(L_b-\ln\rho_{34}^{(0)},\rho_{34}^{(0)}\right),
 \qquad X=1,A,f.
 \label{eq:jet-jet-coefficients}
\end{equation}
These coefficients contain no rapidity logarithms, and require no large-$\rho$ expansion.
Their angular dependence enters through $\eta_3-\eta_4$ and $\phi_b$.
Since $\rho_{34}^{(0)}\ge1$, the polylogarithms have nonpositive real arguments, so the coefficients are real.

For both beam-jet and jet-jet dipoles, the leading-power expansion in $\alpha$ is nonuniform near $\cos\phi_b=0$.
The one-dimensional coefficients are therefore obtained by setting $\cos\phi_b=0$ in eqs.~\eqref{eq:beam-jet-regulated-invariants} and~\eqref{eq:jet-jet-regulated-invariants} before expanding in $\alpha$.

\section{One-dimensional TMD renormalization and evolution}%
\label{app:renormalization-1d}

In this appendix, we collect the RG and RRG equations through NNLO and present the tripole renormalization for the one-dimensional measurement normal to the Born scattering plane, previously studied in ref.~\cite{Gao:2023ivm}.
We use the coupling and anomalous-dimension conventions of appendix~\ref{app:anomalous-dimensions}.

\subsection{Anomalous dimensions and evolution}%
\label{app:renormalization-1d-evolution}

Reflection symmetry about the Born scattering plane makes the one-dimensional TMD soft function even in $b_y$, so the conjugation relation in eq.~\eqref{eq:soft-measurement-conjugation-2d} implies that the soft matrix is Hermitian.
The ultraviolet divergences are absorbed into the renormalization factor $\bm Z^{\rm 1d}$,
\begin{equation}
 \bm S_{\rm bare}^{\rm 1d}
 ={\bigl(\bm Z^{\rm 1d}\bigr)}^\dagger
   \bm S^{\rm 1d}\bm Z^{\rm 1d}.
 \label{eq:soft-renormalization-1d}
\end{equation}
The renormalized soft function then obeys the RG equation~\cite{Kidonakis:1998nf,Kidonakis:1998bk,Aybat:2006mz,Aybat:2006wq,Gao:2023ivm}
\begin{equation}
 \frac{\dd}{\dd\ln\mu}\bm S^{\rm 1d}
 ={\bigl(\bm\Gamma_\mu^{\rm 1d}\bigr)}^\dagger\bm S^{\rm 1d}
  +\bm S^{\rm 1d}\bm\Gamma_\mu^{\rm 1d} .
 \label{eq:soft-rg-1d}
\end{equation}
The anomalous dimension for this measurement is~\cite{Aybat:2006mz,Becher:2009cu,Gardi:2009qi}
\begin{align}
 \bm\Gamma_\mu^{\rm 1d}&=
 \sum_{i<j}\mathbf{T}_i\!\cdot\!\mathbf{T}_j\,
 \gamma_{\rm cusp}(\as)
 \ln\frac{-\sigma_{ij}\nu^2 n_i\cdot n_j-\ii0}{2\mu^2}
 -\frac{C_H}{2}\gamma^s(\as)\bm1
 +\mathcal O(\as^3) , \notag\\
&=\sum_{i<j}\mathbf{T}_i\!\cdot\!\mathbf{T}_j\,
 \gamma_{\rm cusp}(\as)
 \ln\frac{\nu^2 n_i\cdot n_j}{2\mu^2}
 -\frac{C_H}{2}\gamma^s(\as)\bm1 
+ \bm\Gamma_{\mu,\mathrm G}
 +\mathcal O(\as^3) ,
 \label{eq:soft-anomalous-dimension-1d}
\end{align}
where $\bm\Gamma_{\mu,\mathrm G}$ is defined in eq.~\eqref{eq:soft-glauber-contribution}.

Differentiating the dipole coefficients in eq.~\eqref{eq:dipole-shift} with respect to $\ln\nu$ gives the color-diagonal RRG equation
\begin{equation}
 \frac{\dd}{\dd\ln\nu}\bm S^{\rm 1d}
 =C_H K_\nu(L_{b_y},\as)\bm S^{\rm 1d},
 \label{eq:soft-rapidity-rg-1d}
\end{equation}
where $K_\nu$ is defined in eq.~\eqref{eq:soft-rapidity-kernel}.
All six dipoles carry rapidity logarithms for this measurement, yielding the Casimir factor $C_H$, whereas the NNLO tripole contains no rapidity logarithms and therefore leaves eq.~\eqref{eq:soft-rapidity-rg-1d} unmodified.

\subsection{Tripole renormalization}%
\label{app:renormalization-1d-tripole}

We renormalize the connected one-dimensional tripole using the color projection and counterterm subtraction of section~\ref{sec:renormalization-2d-tripole}, with $\bm Z^{\rm 1d}=\bm1+\as\bm Z^{\mathrm{1d},(1)}+\as^2\bm Z^{\mathrm{1d},(2)}+\mathcal O(\as^3)$ and the bare coefficients $\bm S_{\rm bare}^{\mathrm{1d},(n)}$ of eq.~\eqref{eq:bare-expansion}.
Expanding eq.~\eqref{eq:soft-renormalization-1d} through $\as^2$ gives 
\begin{align}
 \bm S^{\mathrm{1d},(2)}
 ={}&\bm S_{\rm bare}^{\mathrm{1d},(2)}-\frac{\beta_0}{\epsilon}\bm S_{\rm bare}^{\mathrm{1d},(1)}
 +{(\bm Z^{\mathrm{1d},(1)\dagger})}^2
 +(\bm Z^{\mathrm{1d},(1)})^2
 -\bm Z^{\mathrm{1d},(2)\dagger}-\bm Z^{\mathrm{1d},(2)}\nonumber\\
 & -\bm Z^{\mathrm{1d},(1)\dagger}\bm S_{\rm bare}^{\mathrm{1d},(1)}
 -\bm S_{\rm bare}^{\mathrm{1d},(1)}\bm Z^{\mathrm{1d},(1)}
 +\bm Z^{\mathrm{1d},(1)\dagger}\bm Z^{\mathrm{1d},(1)} .
 \label{eq:tripole-renormalization-expansion-1d}
\end{align}
The one-loop counterterm is a sum over dipoles,
\begin{align}
 \bm Z^{\mathrm{1d},(1)}=-\sum_{i<j}\mathbf{T}_i\!\cdot\!\mathbf{T}_j\,Z_{ij}^{\mathrm{1d},(1)},\quad
 Z_{ij}^{\mathrm{1d},(1)}=\frac{2}{\epsilon^2}
 -\frac{2}{\epsilon}
  \ln\frac{-\sigma_{ij}\nu^2 n_i\cdot n_j-\ii0}{2\mu^2}.
 \label{eq:tripole-one-loop-counterterm-1d}
\end{align}
The renormalized one-loop soft matrix has the same dipole structure as $\bm Z^{\mathrm{1d},(1)}$,
\begin{align}
 \bm S^{\mathrm{1d},(1)}
 &=4L_{b_y}\sum_{i<j}\mathbf{T}_i\!\cdot\!\mathbf{T}_j
       \ln\frac{n_i\cdot n_j}{2} + \frac{C_H}{2}
 \left[2L_{b_y}^2-4L_{b_y}L_{r_y}-\frac{\pi^2}{3}\right]\bm1.
 \label{eq:tripole-rg-1d-one-loop}
\end{align}
The term proportional to $\bm1$ commutes with $\bm\Gamma_{\mu,\mathrm G}^{(1)}$, so only the dipole sum in the first term of eq.~\eqref{eq:tripole-rg-1d-one-loop} contributes to the commutator.

Projecting eq.~\eqref{eq:tripole-renormalization-expansion-1d} onto the tripole color structure as in section~\ref{sec:renormalization-2d-tripole} gives
\begin{align}
 \bm S_{\rm tri}^{\mathrm{1d},(2)}(b_y)
 =\bigl\{&\bm S_{\rm bare}^{\mathrm{1d},(2)}
 -\bm Z^{\mathrm{1d},(1)\dagger}\bm S_{\rm bare}^{\mathrm{1d},(1)}
 -\bm S_{\rm bare}^{\mathrm{1d},(1)}\bm Z^{\mathrm{1d},(1)}
 +\bm Z^{\mathrm{1d},(1)\dagger}\bm Z^{\mathrm{1d},(1)}\bigr\}_{\rm tri}.
 \label{eq:tripole-renormalization-projection-1d}
\end{align}
For this measurement, $\bm Z_{\mathrm G}^{(1)}$ of eq.~\eqref{eq:tripole-glauber-counterterm} is the anti-Hermitian part of $\bm Z^{\mathrm{1d},(1)}$, i.e. $\bm Z_{\mathrm G}^{(1)}=(\bm Z^{\mathrm{1d},(1)}-\bm Z^{\mathrm{1d},(1)\dagger})/2$.
The simple pole in $\bm Z_{\mathrm G}^{(1)}$ requires the bare one-loop soft matrix through $\mathcal O(\epsilon)$ when evaluating the mixed counterterm.
Using the color identity in eq.~\eqref{eq:tripole-rg-commutator}, we obtain the following tripole projections of the mixed and quadratic counterterms:
\begin{align}
 &\left\{\bm Z^{\mathrm{1d},(1)\dagger}\bm S_{\rm bare}^{\mathrm{1d},(1)}+\bm S_{\rm bare}^{\mathrm{1d},(1)}\bm Z^{\mathrm{1d},(1)}\right\}_{\rm tri}\nonumber\\
 &\qquad=\left[\bm S_{\rm bare}^{\mathrm{1d},(1)},\bm Z_{\mathrm G}^{(1)}\right]\nonumber\\
 &\qquad=-\frac{8\pi}{3}f^{abc}\mathbf{T}_1^a\mathbf{T}_2^b\mathbf{T}_3^c\ln\frac{\hat t}{\hat u}
   \left[\frac{12}{\epsilon^2}+\frac{12L_{b_y}}{\epsilon}
                 +6L_{b_y}^2+\pi^2\right]+\mathcal{O}(\epsilon),
 \label{eq:tripole-mixed-counterterm-1d}
\end{align}
\begin{align}
 \left\{\bm Z^{\mathrm{1d},(1)\dagger}\bm Z^{\mathrm{1d},(1)}\right\}_{\rm tri}
 &=\frac{4\ii\pi}{\epsilon^2}
 \left[\mathbf{T}_1\!\cdot\!\mathbf{T}_2
       +\mathbf{T}_3\!\cdot\!\mathbf{T}_4,\,
       \sum_{i<j}\mathbf{T}_i\!\cdot\!\mathbf{T}_j
       \ln\frac{n_i\cdot n_j}{2}\right]\nonumber\\
 &=-\frac{16\pi}{\epsilon^2}f^{abc}\mathbf{T}_1^a\mathbf{T}_2^b\mathbf{T}_3^c\ln\frac{\hat t}{\hat u}.
 \label{eq:tripole-quadratic-counterterm-1d}
\end{align}
The bare coefficient in eq.~\eqref{eq:tripole-1d} has the Laurent expansion
\begin{align}
 \bm S_{\rm tri,bare}^{\mathrm{1d},(2)}
 &=\frac{8\pi}{3}f^{abc}\mathbf{T}_1^a\mathbf{T}_2^b\mathbf{T}_3^c\,e^{2\epsilon L_{b_y}}
 \ln\frac{\hat t}{\hat u}
 \left[-\frac{6}{\epsilon^2}-\pi^2+\mathcal O(\epsilon)\right]
 \nonumber\\
 &=\frac{8\pi}{3}f^{abc}\mathbf{T}_1^a\mathbf{T}_2^b\mathbf{T}_3^c\ln\frac{\hat t}{\hat u}
 \left[-\frac{6}{\epsilon^2}-\frac{12L_{b_y}}{\epsilon}
       -12L_{b_y}^2-\pi^2+\mathcal O(\epsilon)\right].
 \label{eq:tripole-bare-laurent-1d}
\end{align}
In eq.~\eqref{eq:tripole-renormalization-projection-1d}, the two counterterms cancel all poles and the scale-independent constant terms in the bare coefficient, leaving
\begin{equation}
 \bm S_{\rm tri}^{\mathrm{1d},(2)}(b_y)
 =-16\pi f^{abc}\mathbf{T}_1^a\mathbf{T}_2^b\mathbf{T}_3^c\ln\frac{\hat t}{\hat u}\,L_{b_y}^2.
 \label{eq:tripole-renormalized-1d}
\end{equation}

Equating the $\as^2$ coefficients in eq.~\eqref{eq:soft-rg-1d} and using $\bm\Gamma_{\mu,\mathrm G}^{(1)}$ from eq.~\eqref{eq:tripole-rg-glauber-gamma} gives 
\begin{align}
 \frac{\dd}{\dd\ln\mu}\bm S_{\rm tri}^{\mathrm{1d},(2)}(b_y)
 =\left[\bm S^{\mathrm{1d},(1)},
          \bm\Gamma_{\mu,\mathrm G}^{(1)}\right]
=-64\pi f^{abc}\mathbf{T}_1^a\mathbf{T}_2^b\mathbf{T}_3^c\ln\frac{\hat t}{\hat u}\,L_{b_y}.
 \label{eq:tripole-rg-1d-derivative}
\end{align}
Direct differentiation of eq.~\eqref{eq:tripole-renormalized-1d} reproduces this result.
The RG equation fixes the $L_{b_y}^2$ term, while counterterm subtraction shows that the scale-independent constant vanishes.

\section{Anomalous dimensions}%
\label{app:anomalous-dimensions}

We collect the cusp, non-cusp soft and rapidity anomalous dimensions needed through NNLO~\cite{Fu:2026nkd}, which enter the evolution equations in section~\ref{sec:renormalization-2d} and appendix~\ref{app:renormalization-1d}.
Using $\as=\alpha_s(\mu)/(4\pi)$, we define the perturbative expansions
\begin{equation}
 \gamma_{\rm cusp}(\as)=\sum_{n=0}^{\infty}\as^{n+1}\gamma_n^{\rm cusp},\qquad
 \gamma^s(\as)=\sum_{n=0}^{\infty}\as^{n+1}\gamma_n^s,\qquad
 \gamma^r(\as)=\sum_{n=0}^{\infty}\as^{n+1}\gamma_n^r.
 \label{eq:rg-dipole-coefficients}
\end{equation}
Here $\gamma^r(\as)=K_\nu(0,\as)$ is the non-cusp part of the rapidity kernel of eq.~\eqref{eq:soft-rapidity-kernel}.

The cusp coefficients through two loops are~\cite{Korchemsky:1987wg,Moch:2004pa}
\begin{align}
 \gamma_0^{\rm cusp}&=4,\nonumber\\
 \gamma_1^{\rm cusp}&=C_A\left(\frac{268}{9}-\frac{4\pi^2}{3}\right)
 -\frac{80}{9}T_Fn_f.
 \label{eq:cusp-anomalous-coefficients}
\end{align}
The non-cusp soft coefficients are~\cite{Li:2014afw,Luebbert:2016itl,Li:2016ctv}
\begin{align}
 \gamma_0^s&=0,\nonumber\\
 \gamma_1^s&=C_A\left(\frac{11\pi^2}{9}+28\zeta_3-\frac{808}{27}\right)
 +T_Fn_f\left(\frac{224}{27}-\frac{4\pi^2}{9}\right).
 \label{eq:soft-noncusp-coefficients}
\end{align}
The non-cusp rapidity coefficients are~\cite{Gehrmann:2012ze,Gehrmann:2014yya,Luebbert:2016itl,Echevarria:2015byo,Li:2016axz,Li:2016ctv}
\begin{equation}
 \gamma_0^r=0,\qquad
 \gamma_1^r=C_A\left(28\zeta_3-\frac{808}{27}\right)
 +\frac{224}{27}T_Fn_f.
 \label{eq:soft-rapidity-coefficients}
\end{equation}
The running coupling satisfies
\begin{equation}
 \frac{\dd\as}{\dd\ln\mu}=-2\beta_0\as^2+\mathcal O(\as^3),\qquad
 \beta_0=\frac{11}{3}C_A-\frac{4}{3}T_Fn_f.
 \label{eq:coupling-running}
\end{equation}

\bibliographystyle{JHEP}
\bibliography{soft}

@article{Haag:2025dissecting,
  author        = {Haag, J{\"u}rg},
  title         = {{Dissecting exclusive multijet cross sections}},
  eprint        = {2509.06612},
  archivePrefix = {arXiv},
  primaryClass  = {hep-ph},
  doi           = {10.1007/JHEP05(2026)101},
  journal       = {JHEP},
  volume        = {05},
  pages         = {101},
  year          = {2026}
}

@article{Nogueira:1993qgraf,
  author  = {Nogueira, P.},
  title   = {Automatic {Feynman} graph generation},
  journal = {J. Comput. Phys.},
  volume  = {105},
  number  = {2},
  pages   = {279--289},
  doi     = {10.1006/jcph.1993.1074},
  year    = {1993}
}

@article{Fu:2024fgj,
  author        = {Fu, Rong-Jun and Rahn, Rudi and Shao, Ding Yu and Waalewijn, Wouter J. and Wu, Bin},
  title         = {{$q_T$-slicing with multiple jets}},
  eprint        = {2412.05358},
  archivePrefix = {arXiv},
  primaryClass  = {hep-ph},
  journal       = {Phys. Rev. Lett.},
  volume        = {135},
  number        = {17},
  pages         = {171903},
  doi           = {10.1103/htvz-wz1p},
  year          = {2025}
}

@article{Fu:2026nkd,
    author = "Fu, Rong-Jun and Rahn, Rudi and Shao, Ding Yu and Waalewijn, Wouter J. and Wu, Bin",
    title = "{Resummed azimuthal decorrelation and transverse momentum imbalance of dijets at the LHC}",
    eprint = "2602.20249",
    archivePrefix = "arXiv",
    primaryClass = "hep-ph",
    doi = "10.1007/JHEP08(2026)105",
    journal = "JHEP",
    volume = "08",
    pages = "105",
    year = "2026"
}

@article{Mantry:2009qz,
    author = "Mantry, Sonny and Petriello, Frank",
    title = "{Factorization and Resummation of Higgs Boson Differential Distributions in Soft-Collinear Effective Theory}",
    eprint = "0911.4135",
    archivePrefix = "arXiv",
    primaryClass = "hep-ph",
    doi = "10.1103/PhysRevD.81.093007",
    journal = "Phys. Rev. D",
    volume = "81",
    pages = "093007",
    year = "2010"
}

@article{Li:2011zp,
  author        = {Li, Ye and Mantry, Sonny and Petriello, Frank},
  title         = {An Exclusive Soft Function for {Drell--Yan} at Next-to-Next-to-Leading Order},
  eprint        = {1105.5171},
  archivePrefix = {arXiv},
  primaryClass  = {hep-ph},
  doi           = {10.1103/PhysRevD.84.094014},
  journal       = {Phys. Rev. D},
  volume        = {84},
  pages         = {094014},
  year          = {2011},
  reportNumber  = "ANL-HEP-PR-11-35, NUHEP-TH-11-16"
}

@article{Li:2016ctv,
    author = "Li, Ye and Zhu, Hua Xing",
    title = "{Bootstrapping Rapidity Anomalous Dimensions for Transverse-Momentum Resummation}",
    eprint = "1604.01404",
    archivePrefix = "arXiv",
    primaryClass = "hep-ph",
    reportNumber = "FERMILAB-PUB-16-067-PPD-T, MIT-CTP-4796",
    doi = "10.1103/PhysRevLett.118.022004",
    journal = "Phys. Rev. Lett.",
    volume = "118",
    number = "2",
    pages = "022004",
    year = "2017"
}

@article{Gao:2023ivm,
  author        = {Gao, Anjie and Li, Hai Tao and Moult, Ian and Zhu, Hua Xing},
  title         = {The transverse energy-energy correlator at next-to-next-to-next-to-leading logarithm},
  eprint        = {2312.16408},
  archivePrefix = {arXiv},
  primaryClass  = {hep-ph},
  doi           = {10.1007/JHEP09(2024)072},
  journal       = {JHEP},
  volume        = {09},
  pages         = {072},
  year          = {2024},
  reportNumber  = "MIT-CTP 5662"
}

@article{Liu:2024hfa,
  author        = {Liu, Ze Long and Monni, Pier Francesco},
  title         = {The two-loop fully differential soft function for {$Q\overline{Q}V$} production at lepton colliders},
  eprint        = {2411.13466},
  archivePrefix = {arXiv},
  primaryClass  = {hep-ph},
  doi           = {10.1007/JHEP03(2025)096},
  journal       = {JHEP},
  volume        = {03},
  pages         = {096},
  year          = {2025},
  reportNumber  = "CERN-TH-2024-203"
}

@article{Liu:2025soft,
    author = "Liu, Ze Long and Monni, Pier Francesco",
    title = "{Analytical Soft Functions for Heavy-Quark Final States at Hadron Colliders}",
    eprint = "2511.23280",
    archivePrefix = "arXiv",
    primaryClass = "hep-ph",
    reportNumber = "CERN-TH-2025-244",
    doi = "10.1103/2ksm-243x",
    journal = "Phys. Rev. Lett.",
    volume = "136",
    number = "23",
    pages = "231902",
    year = "2026"
}

@article{Gatheral:1983cz,
  author       = {Gatheral, J. G. M.},
  title        = {Exponentiation of Eikonal Cross-sections in Nonabelian Gauge Theories},
  doi          = {10.1016/0370-2693(83)90112-0},
  journal      = {Phys. Lett. B},
  volume       = {133},
  pages        = {90--94},
  year         = {1983},
  reportNumber = "DAMTP 83/3"
}

@article{Frenkel:1984pz,
  author  = {Frenkel, J. and Taylor, J. C.},
  title   = {Non-abelian eikonal exponentiation},
  doi     = {10.1016/0550-3213(84)90294-3},
  journal = {Nucl. Phys. B},
  volume  = {246},
  pages   = {231--245},
  year    = {1984},
  number  = {2},
  issn    = {0550-3213},
  url     = {https://www.sciencedirect.com/science/article/pii/0550321384902943}
}

@article{Catani:1999ss,
  author        = {Catani, Stefano and Grazzini, Massimiliano},
  title         = {Infrared factorization of tree-level {QCD} amplitudes at the next-to-next-to-leading order and beyond},
  eprint        = {hep-ph/9908523},
  archivePrefix = {arXiv},
  doi           = {10.1016/S0550-3213(99)00778-6},
  journal       = {Nucl. Phys. B},
  volume        = {570},
  pages         = {287--325},
  year          = {2000},
  reportNumber  = "CERN-TH-99-263, ETH-TH-99-22"
}

@article{Henn:2013pwa,
  author        = {Henn, Johannes M.},
  title         = {Multiloop integrals in dimensional regularization made simple},
  eprint        = {1304.1806},
  archivePrefix = {arXiv},
  primaryClass  = {hep-th},
  doi           = {10.1103/PhysRevLett.110.251601},
  journal       = {Phys. Rev. Lett.},
  volume        = {110},
  pages         = {251601},
  year          = {2013}
}

@article{Kelley:2010fn,
    author = "Kelley, Randall and Schwartz, Matthew D.",
    title = "{1-loop matching and NNLL resummation for all partonic 2 to 2 processes in QCD}",
    eprint = "1008.2759",
    archivePrefix = "arXiv",
    primaryClass = "hep-ph",
    doi = "10.1103/PhysRevD.83.045022",
    journal = "Phys. Rev. D",
    volume = "83",
    pages = "045022",
    year = "2011"
}

@article{Broggio:2014hoa,
  author        = "Broggio, Alessandro and Ferroglia, Andrea and Pecjak, Ben D. and Zhang, Zhibai",
  title         = "{NNLO hard functions in massless QCD}",
  eprint        = "1409.5294",
  archivePrefix = "arXiv",
  primaryClass  = "hep-ph",
  reportNumber  = "IPPP-14-81, DCPT-14-162, PSI-PR-14-11",
  doi           = "10.1007/JHEP12(2014)005",
  journal       = "JHEP",
  volume        = "12",
  pages         = "005",
  year          = "2014"
}

@article{Moult:2015aoa,
    author = "Moult, Ian and Stewart, Iain W. and Tackmann, Frank J. and Waalewijn, Wouter J.",
    title = "{Employing Helicity Amplitudes for Resummation}",
    eprint = "1508.02397",
    archivePrefix = "arXiv",
    primaryClass = "hep-ph",
    reportNumber = "MIT-CTP-4303, NIKHEF-2014-022, INT-PUB-11-044, DESY-15-065",
    doi = "10.1103/PhysRevD.93.094003",
    journal = "Phys. Rev. D",
    volume = "93",
    number = "9",
    pages = "094003",
    year = "2016"
}

@article{Chien:2022wiq,
  author        = "Chien, Yang-Ting and Rahn, Rudi and Shao, Ding Yu and Waalewijn, Wouter J. and Wu, Bin",
  title         = "{Precision boson-jet azimuthal decorrelation at hadron colliders}",
  eprint        = "2205.05104",
  archivePrefix = "arXiv",
  primaryClass  = "hep-ph",
  doi           = "10.1007/JHEP02(2023)256",
  journal       = "JHEP",
  volume        = "02",
  pages         = "256",
  year          = "2023"
}

@article{Chien:2020hzh,
  author        = "Chien, Yang-Ting and Rahn, Rudi and Schrijnder van Velzen, Solange and Shao, Ding Yu and Waalewijn, Wouter J. and Wu, Bin",
  title         = "{Recoil-free azimuthal angle for precision boson-jet correlation}",
  eprint        = "2005.12279",
  archivePrefix = "arXiv",
  primaryClass  = "hep-ph",
  reportNumber  = "CERN-TH-2020-078, Nikhef 20-008",
  doi           = "10.1016/j.physletb.2021.136124",
  journal       = "Phys. Lett. B",
  volume        = "815",
  pages         = "136124",
  year          = "2021"
}

@article{Becher:2016mmh,
  author        = "Becher, Thomas and Neubert, Matthias and Rothen, Lorena and Shao, Ding Yu",
  title         = "{Factorization and Resummation for Jet Processes}",
  eprint        = "1605.02737",
  archivePrefix = "arXiv",
  primaryClass  = "hep-ph",
  reportNumber  = "DESY-16-052, MITP-16-042",
  doi           = "10.1007/JHEP11(2016)019",
  journal       = "JHEP",
  volume        = "11",
  pages         = "019",
  year          = "2016",
  note          = "[Erratum: JHEP 05, 154 (2017)]"
}

@misc{Salam:WTAUnpublished,
  author       = "Salam, Gavin",
  title        = "{$E_t^\infty$ Scheme}",
  howpublished = "Unpublished"
}

@article{Catani:2007vq,
  author        = "Catani, Stefano and Grazzini, Massimiliano",
  title         = "{An NNLO subtraction formalism in hadron collisions and its application to Higgs boson production at the LHC}",
  eprint        = "hep-ph/0703012",
  archivePrefix = "arXiv",
  doi           = "10.1103/PhysRevLett.98.222002",
  journal       = "Phys. Rev. Lett.",
  volume        = "98",
  pages         = "222002",
  year          = "2007"
}

@article{Boughezal:2015dva,
  author        = "Boughezal, Radja and Focke, Christfried and Liu, Xiaohui and Petriello, Frank",
  title         = "{$W$-boson production in association with a jet at next-to-next-to-leading order in perturbative QCD}",
  eprint        = "1504.02131",
  archivePrefix = "arXiv",
  primaryClass  = "hep-ph",
  doi           = "10.1103/PhysRevLett.115.062002",
  journal       = "Phys. Rev. Lett.",
  volume        = "115",
  number        = "6",
  pages         = "062002",
  year          = "2015"
}

@article{Gaunt:2015pea,
  author        = "Gaunt, Jonathan and Stahlhofen, Maximilian and Tackmann, Frank J. and Walsh, Jonathan R.",
  title         = "{N-jettiness Subtractions for NNLO QCD Calculations}",
  eprint        = "1505.04794",
  archivePrefix = "arXiv",
  primaryClass  = "hep-ph",
  reportNumber  = "DESY-15-066",
  doi           = "10.1007/JHEP09(2015)058",
  journal       = "JHEP",
  volume        = "09",
  pages         = "058",
  year          = "2015"
}

@article{Bauer:2000ew,
  author        = "Bauer, Christian W. and Fleming, Sean and Luke, Michael E.",
  title         = "{Summing Sudakov logarithms in $B \to X_s \gamma$ in effective field theory}",
  eprint        = "hep-ph/0005275",
  archivePrefix = "arXiv",
  reportNumber  = "UTPT-00-03",
  doi           = "10.1103/PhysRevD.63.014006",
  journal       = "Phys. Rev. D",
  volume        = "63",
  pages         = "014006",
  year          = "2000"
}

@article{Bauer:2000yr,
  author        = "Bauer, Christian W. and Fleming, Sean and Pirjol, Dan and Stewart, Iain W.",
  title         = "{An Effective field theory for collinear and soft gluons: Heavy to light decays}",
  eprint        = "hep-ph/0011336",
  archivePrefix = "arXiv",
  reportNumber  = "UCSD-PTH-00-28",
  doi           = "10.1103/PhysRevD.63.114020",
  journal       = "Phys. Rev. D",
  volume        = "63",
  pages         = "114020",
  year          = "2001"
}

@article{Bauer:2001ct,
  author        = "Bauer, Christian W. and Stewart, Iain W.",
  title         = "{Invariant operators in collinear effective theory}",
  eprint        = "hep-ph/0107001",
  archivePrefix = "arXiv",
  reportNumber  = "UCSD-PTH-01-09",
  doi           = "10.1016/S0370-2693(01)00902-9",
  journal       = "Phys. Lett. B",
  volume        = "516",
  pages         = "134--142",
  year          = "2001"
}

@article{Bauer:2001yt,
  author        = "Bauer, Christian W. and Pirjol, Dan and Stewart, Iain W.",
  title         = "{Soft collinear factorization in effective field theory}",
  eprint        = "hep-ph/0109045",
  archivePrefix = "arXiv",
  reportNumber  = "UCSD-PTH-01-15",
  doi           = "10.1103/PhysRevD.65.054022",
  journal       = "Phys. Rev. D",
  volume        = "65",
  pages         = "054022",
  year          = "2002"
}

@article{Bauer:2002nz,
  author        = "Bauer, Christian W. and Fleming, Sean and Pirjol, Dan and Rothstein, Ira Z. and Stewart, Iain W.",
  title         = "{Hard scattering factorization from effective field theory}",
  eprint        = "hep-ph/0202088",
  archivePrefix = "arXiv",
  reportNumber  = "UCSD-PTH-02-03",
  doi           = "10.1103/PhysRevD.66.014017",
  journal       = "Phys. Rev. D",
  volume        = "66",
  pages         = "014017",
  year          = "2002"
}

@article{Beneke:2002ph,
  author        = "Beneke, M. and Chapovsky, A. P. and Diehl, M. and Feldmann, T.",
  title         = "{Soft collinear effective theory and heavy to light currents beyond leading power}",
  eprint        = "hep-ph/0206152",
  archivePrefix = "arXiv",
  reportNumber  = "PITHA-02-09",
  doi           = "10.1016/S0550-3213(02)00687-9",
  journal       = "Nucl. Phys. B",
  volume        = "643",
  pages         = "431--476",
  year          = "2002"
}

@article{Stewart:2010tn,
  author        = "Stewart, Iain W. and Tackmann, Frank J. and Waalewijn, Wouter J.",
  title         = "{N-Jettiness: An Inclusive Event Shape to Veto Jets}",
  eprint        = "1004.2489",
  archivePrefix = "arXiv",
  primaryClass  = "hep-ph",
  reportNumber  = "MIT-CTP-4139",
  doi           = "10.1103/PhysRevLett.105.092002",
  journal       = "Phys. Rev. Lett.",
  volume        = "105",
  pages         = "092002",
  year          = "2010"
}

@article{Bell:2023yso,
  author        = "Bell, Guido and Dehnadi, Bahman and Mohrmann, Tobias and Rahn, Rudi",
  title         = "{The NNLO soft function for N-jettiness in hadronic collisions}",
  eprint        = "2312.11626",
  archivePrefix = "arXiv",
  primaryClass  = "hep-ph",
  reportNumber  = "SI-HEP-2022-20, P3H-22-065, DESY-23-205",
  doi           = "10.1007/JHEP07(2024)077",
  journal       = "JHEP",
  volume        = "07",
  pages         = "077",
  year          = "2024"
}

@article{Agarwal:2024gws,
  author        = "Agarwal, Prem and Melnikov, Kirill and Pedron, Ivan",
  title         = "{N-jettiness soft function at next-to-next-to-leading order in perturbative QCD}",
  eprint        = "2403.03078",
  archivePrefix = "arXiv",
  primaryClass  = "hep-ph",
  reportNumber  = "TTP24-004, P3H-24-014",
  doi           = "10.1007/JHEP05(2024)005",
  journal       = "JHEP",
  volume        = "05",
  pages         = "005",
  year          = "2024"
}

@article{Buonocore:2022mle,
  author        = {Buonocore, Luca and Grazzini, Massimiliano and Haag, J{\"u}rg and Rottoli, Luca and Savoini, Chiara},
  title         = "{Effective transverse momentum in multiple jet production at hadron colliders}",
  eprint        = "2201.11519",
  archivePrefix = "arXiv",
  primaryClass  = "hep-ph",
  doi           = "10.1103/PhysRevD.106.014008",
  journal       = "Phys. Rev. D",
  volume        = "106",
  number        = "1",
  pages         = "014008",
  year          = "2022"
}

@article{Buonocore:2023rdw,
  author        = {Buonocore, Luca and Grazzini, Massimiliano and Haag, J{\"u}rg and Rottoli, Luca and Savoini, Chiara},
  title         = "{Exploring slicing variables for jet processes}",
  eprint        = "2307.11570",
  archivePrefix = "arXiv",
  primaryClass  = "hep-ph",
  reportNumber  = "ZU-TH 36/23",
  doi           = "10.1007/JHEP12(2023)193",
  journal       = "JHEP",
  volume        = "12",
  pages         = "193",
  year          = "2023"
}

@article{Bertolini:2013iqa,
  author        = "Bertolini, Daniele and Chan, Tucker and Thaler, Jesse",
  title         = "{Jet Observables Without Jet Algorithms}",
  eprint        = "1310.7584",
  archivePrefix = "arXiv",
  primaryClass  = "hep-ph",
  reportNumber  = "MIT-CTP-4502",
  doi           = "10.1007/JHEP04(2014)013",
  journal       = "JHEP",
  volume        = "04",
  pages         = "013",
  year          = "2014"
}

@article{Gehrmann:2012ze,
  author        = "Gehrmann, Thomas and Lubbert, Thomas and Yang, Li Lin",
  title         = "{Transverse parton distribution functions at next-to-next-to-leading order: the quark-to-quark case}",
  eprint        = "1209.0682",
  archivePrefix = "arXiv",
  primaryClass  = "hep-ph",
  doi           = "10.1103/PhysRevLett.109.242003",
  journal       = "Phys. Rev. Lett.",
  volume        = "109",
  pages         = "242003",
  year          = "2012"
}

@article{Gehrmann:2014yya,
  author        = "Gehrmann, Thomas and Luebbert, Thomas and Yang, Li Lin",
  title         = "{Calculation of the transverse parton distribution functions at next-to-next-to-leading order}",
  eprint        = "1403.6451",
  archivePrefix = "arXiv",
  primaryClass  = "hep-ph",
  reportNumber  = "DESY-14-037",
  doi           = "10.1007/JHEP06(2014)155",
  journal       = "JHEP",
  volume        = "06",
  pages         = "155",
  year          = "2014"
}

@article{Luebbert:2016itl,
  author        = {L{\"u}bbert, Thomas and Oredsson, Joel and Stahlhofen, Maximilian},
  title         = "{Rapidity renormalized TMD soft and beam functions at two loops}",
  eprint        = "1602.01829",
  archivePrefix = "arXiv",
  primaryClass  = "hep-ph",
  reportNumber  = "DESY-16-024, MITP-16-017",
  doi           = "10.1007/JHEP03(2016)168",
  journal       = "JHEP",
  volume        = "03",
  pages         = "168",
  year          = "2016"
}

@article{Echevarria:2016scs,
  author        = "Echevarria, Miguel G. and Scimemi, Ignazio and Vladimirov, Alexey",
  title         = "{Unpolarized Transverse Momentum Dependent Parton Distribution and Fragmentation Functions at next-to-next-to-leading order}",
  eprint        = "1604.07869",
  archivePrefix = "arXiv",
  primaryClass  = "hep-ph",
  doi           = "10.1007/JHEP09(2016)004",
  journal       = "JHEP",
  volume        = "09",
  pages         = "004",
  year          = "2016"
}

@article{Luo:2019hmp,
  author        = "Luo, Ming-Xing and Wang, Xing and Xu, Xiaofeng and Yang, Li Lin and Yang, Tong-Zhi and Zhu, Hua Xing",
  title         = "{Transverse Parton Distribution and Fragmentation Functions at NNLO: the Quark Case}",
  eprint        = "1908.03831",
  archivePrefix = "arXiv",
  primaryClass  = "hep-ph",
  doi           = "10.1007/JHEP10(2019)083",
  journal       = "JHEP",
  volume        = "10",
  pages         = "083",
  year          = "2019"
}

@article{Luo:2019bmw,
  author        = "Luo, Ming-Xing and Yang, Tong-Zhi and Zhu, Hua Xing and Zhu, Yu Jiao",
  title         = "{Transverse Parton Distribution and Fragmentation Functions at NNLO: the Gluon Case}",
  eprint        = "1909.13820",
  archivePrefix = "arXiv",
  primaryClass  = "hep-ph",
  doi           = "10.1007/JHEP01(2020)040",
  journal       = "JHEP",
  volume        = "01",
  pages         = "040",
  year          = "2020"
}

@article{Gao:2019ojf,
  author        = "Gao, AnJie and Li, Hai Tao and Moult, Ian and Zhu, Hua Xing",
  title         = "{Precision QCD Event Shapes at Hadron Colliders: The Transverse Energy-Energy Correlator in the Back-to-Back Limit}",
  eprint        = "1901.04497",
  archivePrefix = "arXiv",
  primaryClass  = "hep-ph",
  doi           = "10.1103/PhysRevLett.123.062001",
  journal       = "Phys. Rev. Lett.",
  volume        = "123",
  number        = "6",
  pages         = "062001",
  year          = "2019"
}

@article{Echevarria:2015byo,
  author        = "Echevarria, Miguel G. and Scimemi, Ignazio and Vladimirov, Alexey",
  title         = "{Universal transverse momentum dependent soft function at NNLO}",
  eprint        = "1511.05590",
  archivePrefix = "arXiv",
  primaryClass  = "hep-ph",
  reportNumber  = "NIKHEF-2015-34",
  doi           = "10.1103/PhysRevD.93.054004",
  journal       = "Phys. Rev. D",
  volume        = "93",
  number        = "5",
  pages         = "054004",
  year          = "2016"
}

@article{Gutierrez-Reyes:2019vbx,
  author        = "Gutierrez-Reyes, Daniel and Scimemi, Ignazio and Waalewijn, Wouter J. and Zoppi, Lorenzo",
  title         = "{Transverse momentum dependent distributions in $e^+e^-$ and semi-inclusive deep-inelastic scattering using jets}",
  eprint        = "1904.04259",
  archivePrefix = "arXiv",
  primaryClass  = "hep-ph",
  reportNumber  = "Nikhef 2019-009",
  doi           = "10.1007/JHEP10(2019)031",
  journal       = "JHEP",
  volume        = "10",
  pages         = "031",
  year          = "2019"
}

@article{Fang:2024auf,
  author        = "Fang, Shen and Gao, Mei-Sen and Li, Hai Tao and Shao, Ding Yu",
  title         = "{N$^{3}$LL + $ \mathcal{O}\left({\alpha}_s^2\right) $ predictions of lepton-jet azimuthal angular distribution in deep-inelastic scattering}",
  eprint        = "2409.09248",
  archivePrefix = "arXiv",
  primaryClass  = "hep-ph",
  doi           = "10.1007/JHEP01(2025)029",
  journal       = "JHEP",
  volume        = "01",
  pages         = "029",
  year          = "2025"
}

@article{Neill:2016vbi,
  author        = "Neill, Duff and Scimemi, Ignazio and Waalewijn, Wouter J.",
  title         = "{Jet axes and universal transverse-momentum-dependent fragmentation}",
  eprint        = "1612.04817",
  archivePrefix = "arXiv",
  primaryClass  = "hep-ph",
  reportNumber  = "NIKHEF-2016-051, NIKHEF 2016-051",
  doi           = "10.1007/JHEP04(2017)020",
  journal       = "JHEP",
  volume        = "04",
  pages         = "020",
  year          = "2017"
}

@article{Dasgupta:2001sh,
  author        = "Dasgupta, M. and Salam, G. P.",
  title         = "{Resummation of nonglobal QCD observables}",
  eprint        = "hep-ph/0104277",
  archivePrefix = "arXiv",
  reportNumber  = "DESY-01-055, CERN-TH-2001-110, LPTHE-01-21",
  doi           = "10.1016/S0370-2693(01)00725-0",
  journal       = "Phys. Lett. B",
  volume        = "512",
  pages         = "323--330",
  year          = "2001"
}

@article{Gutierrez-Reyes:2018qez,
  author        = "Gutierrez-Reyes, Daniel and Scimemi, Ignazio and Waalewijn, Wouter J. and Zoppi, Lorenzo",
  title         = "{Transverse momentum dependent distributions with jets}",
  eprint        = "1807.07573",
  archivePrefix = "arXiv",
  primaryClass  = "hep-ph",
  reportNumber  = "Nikhef 2018-034",
  doi           = "10.1103/PhysRevLett.121.162001",
  journal       = "Phys. Rev. Lett.",
  volume        = "121",
  number        = "16",
  pages         = "162001",
  year          = "2018"
}

@article{Cacciari:2008gp,
  author        = "Cacciari, Matteo and Salam, Gavin P. and Soyez, Gregory",
  title         = "{The anti-$k_t$ jet clustering algorithm}",
  eprint        = "0802.1189",
  archivePrefix = "arXiv",
  primaryClass  = "hep-ph",
  reportNumber  = "LPTHE-07-03",
  doi           = "10.1088/1126-6708/2008/04/063",
  journal       = "JHEP",
  volume        = "04",
  pages         = "063",
  year          = "2008"
}

@article{Chien:2015cka,
  author        = "Chien, Yang-Ting and Hornig, Andrew and Lee, Christopher",
  title         = "{Soft-collinear mode for jet cross sections in soft collinear effective theory}",
  eprint        = "1509.04287",
  archivePrefix = "arXiv",
  primaryClass  = "hep-ph",
  reportNumber  = "LA-UR-15-26983, INT-PUB-15-060",
  doi           = "10.1103/PhysRevD.93.014033",
  journal       = "Phys. Rev. D",
  volume        = "93",
  number        = "1",
  pages         = "014033",
  year          = "2016"
}

@article{Catani:1996vz,
  author        = "Catani, S. and Seymour, M. H.",
  title         = "{A General algorithm for calculating jet cross-sections in NLO QCD}",
  eprint        = "hep-ph/9605323",
  archivePrefix = "arXiv",
  reportNumber  = "CERN-TH-96-029, CERN-TH-96-29",
  doi           = "10.1016/S0550-3213(96)00589-5",
  journal       = "Nucl. Phys. B",
  volume        = "485",
  pages         = "291--419",
  year          = "1997",
  note          = "[Erratum: Nucl.Phys.B 510, 503--504 (1998)]"
}

@article{Becher:2015hka,
  author        = "Becher, Thomas and Neubert, Matthias and Rothen, Lorena and Shao, Ding Yu",
  title         = "{Effective Field Theory for Jet Processes}",
  eprint        = "1508.06645",
  archivePrefix = "arXiv",
  primaryClass  = "hep-ph",
  reportNumber  = "MITP-15-065",
  doi           = "10.1103/PhysRevLett.116.192001",
  journal       = "Phys. Rev. Lett.",
  volume        = "116",
  number        = "19",
  pages         = "192001",
  year          = "2016"
}

@article{Fang:2023thw,
  author        = "Fang, Shen and Ke, Weiyao and Shao, Ding Yu and Terry, John",
  title         = "{Precision three-dimensional imaging of nuclei using recoil-free jets}",
  eprint        = "2311.02150",
  archivePrefix = "arXiv",
  primaryClass  = "hep-ph",
  reportNumber  = "LA-UR-23-30764",
  doi           = "10.1007/JHEP05(2024)066",
  journal       = "JHEP",
  volume        = "05",
  pages         = "066",
  year          = "2024"
}

@article{Becher:2016omr,
  author        = "Becher, Thomas and Pecjak, Benjamin D. and Shao, Ding Yu",
  title         = "{Factorization for the light-jet mass and hemisphere soft function}",
  eprint        = "1610.01608",
  archivePrefix = "arXiv",
  primaryClass  = "hep-ph",
  reportNumber  = "IPPP-16-84",
  doi           = "10.1007/JHEP12(2016)018",
  journal       = "JHEP",
  volume        = "12",
  pages         = "018",
  year          = "2016"
}

@article{Larkoski:2015zka,
  author        = "Larkoski, Andrew J. and Moult, Ian and Neill, Duff",
  title         = "{Non-Global Logarithms, Factorization, and the Soft Substructure of Jets}",
  eprint        = "1501.04596",
  archivePrefix = "arXiv",
  primaryClass  = "hep-ph",
  reportNumber  = "MIT--CTP-4635",
  doi           = "10.1007/JHEP09(2015)143",
  journal       = "JHEP",
  volume        = "09",
  pages         = "143",
  year          = "2015"
}

@article{Caron-Huot:2015bja,
  author        = "Caron-Huot, Simon",
  title         = "{Resummation of non-global logarithms and the BFKL equation}",
  eprint        = "1501.03754",
  archivePrefix = "arXiv",
  primaryClass  = "hep-ph",
  doi           = "10.1007/JHEP03(2018)036",
  journal       = "JHEP",
  volume        = "03",
  pages         = "036",
  year          = "2018"
}

@article{Chien:2019gyf,
  author        = "Chien, Yang-Ting and Shao, Ding Yu and Wu, Bin",
  title         = "{Resummation of Boson-Jet Correlation at Hadron Colliders}",
  eprint        = "1905.01335",
  archivePrefix = "arXiv",
  primaryClass  = "hep-ph",
  reportNumber  = "CERN-TH-2019-059, MIT-CTP 5118",
  doi           = "10.1007/JHEP11(2019)025",
  journal       = "JHEP",
  volume        = "11",
  pages         = "025",
  year          = "2019"
}

@article{Chiu:2011qc,
  author        = "Chiu, Jui-Yu and Jain, Ambar and Neill, Duff and Rothstein, Ira Z.",
  title         = "{The Rapidity Renormalization Group}",
  eprint        = "1104.0881",
  archivePrefix = "arXiv",
  primaryClass  = "hep-ph",
  doi           = "10.1103/PhysRevLett.108.151601",
  journal       = "Phys. Rev. Lett.",
  volume        = "108",
  pages         = "151601",
  year          = "2012"
}

@article{Chiu:2012ir,
  author        = "Chiu, Jui-Yu and Jain, Ambar and Neill, Duff and Rothstein, Ira Z.",
  title         = "{A Formalism for the Systematic Treatment of Rapidity Logarithms in Quantum Field Theory}",
  eprint        = "1202.0814",
  archivePrefix = "arXiv",
  primaryClass  = "hep-ph",
  reportNumber  = "INT-PUB-11-057, CALT-68-2864",
  doi           = "10.1007/JHEP05(2012)084",
  journal       = "JHEP",
  volume        = "05",
  pages         = "084",
  year          = "2012"
}

@article{Banfi:2008qs,
    author = "Banfi, Andrea and Dasgupta, Mrinal and Delenda, Yazid",
    title = "{Azimuthal decorrelations between QCD jets at all orders}",
    eprint = "0804.3786",
    archivePrefix = "arXiv",
    primaryClass = "hep-ph",
    reportNumber = "MAN-HEP-2008-6, BICOCCA-FT-08-4",
    doi = "10.1016/j.physletb.2008.05.065",
    journal = "Phys. Lett. B",
    volume = "665",
    pages = "86--91",
    year = "2008"
}

@article{Kang:2020xez,
    author = "Kang, Zhong-Bo and Lee, Kyle and Shao, Ding Yu and Terry, John",
    title = "{The Sivers Asymmetry in Hadronic Dijet Production}",
    eprint = "2008.05470",
    archivePrefix = "arXiv",
    primaryClass = "hep-ph",
    doi = "10.1007/JHEP02(2021)066",
    journal = "JHEP",
    volume = "02",
    pages = "066",
    year = "2021"
}

@article{Balsiger:2018ezi,
    author = "Balsiger, Marcel and Becher, Thomas and Shao, Ding Yu",
    title = "{Non-global logarithms in jet and isolation cone cross sections}",
    eprint = "1803.07045",
    archivePrefix = "arXiv",
    primaryClass = "hep-ph",
    reportNumber = "CERN-TH-2018-187",
    doi = "10.1007/JHEP08(2018)104",
    journal = "JHEP",
    volume = "08",
    pages = "104",
    year = "2018"
}

@article{Li:2016axz,
    author = "Li, Ye and Neill, Duff and Zhu, Hua Xing",
    title = "{An exponential regulator for rapidity divergences}",
    eprint = "1604.00392",
    archivePrefix = "arXiv",
    primaryClass = "hep-ph",
    reportNumber = "FERMILAB-PUB-16-090-PPD-T, MIT-CTP-4795",
    doi = "10.1016/j.nuclphysb.2020.115193",
    journal = "Nucl. Phys. B",
    volume = "960",
    pages = "115193",
    year = "2020"
}

@article{Gardi:2013ita,
    author = "Gardi, Einan and Smillie, Jennifer M. and White, Chris D.",
    title = "{The Non-Abelian Exponentiation theorem for multiple Wilson lines}",
    eprint = "1304.7040",
    archivePrefix = "arXiv",
    primaryClass = "hep-ph",
    reportNumber = "EDINBURGH-2013-07",
    doi = "10.1007/JHEP06(2013)088",
    journal = "JHEP",
    volume = "06",
    pages = "088",
    year = "2013"
}

@article{Mitov:2010rp,
    author = "Mitov, Alexander and Sterman, George and Sung, Ilmo",
    title = "{Diagrammatic Exponentiation for Products of Wilson Lines}",
    eprint = "1008.0099",
    archivePrefix = "arXiv",
    primaryClass = "hep-ph",
    reportNumber = "YITP-SB-10-26",
    doi = "10.1103/PhysRevD.82.096010",
    journal = "Phys. Rev. D",
    volume = "82",
    pages = "096010",
    year = "2010"
}

@article{Catani:2000pi,
    author = "Catani, Stefano and Grazzini, Massimiliano",
    title = "{The soft gluon current at one loop order}",
    eprint = "hep-ph/0007142",
    archivePrefix = "arXiv",
    reportNumber = "CERN-TH-2000-184",
    doi = "10.1016/S0550-3213(00)00572-1",
    journal = "Nucl. Phys. B",
    volume = "591",
    pages = "435--454",
    year = "2000"
}

@article{Becher:2009cu,
    author = "Becher, Thomas and Neubert, Matthias",
    title = "{Infrared singularities of scattering amplitudes in perturbative QCD}",
    eprint = "0901.0722",
    archivePrefix = "arXiv",
    primaryClass = "hep-ph",
    reportNumber = "FERMILAB-PUB-09-002-T, MZ-TH-09-01",
    doi = "10.1103/PhysRevLett.102.162001",
    journal = "Phys. Rev. Lett.",
    volume = "102",
    pages = "162001",
    year = "2009",
    note = "[Erratum: Phys.Rev.Lett. 111, 199905 (2013)]"
}

@article{Gardi:2009qi,
    author = "Gardi, Einan and Magnea, Lorenzo",
    title = "{Factorization constraints for soft anomalous dimensions in QCD scattering amplitudes}",
    eprint = "0901.1091",
    archivePrefix = "arXiv",
    primaryClass = "hep-ph",
    reportNumber = "EDINBURGH-2008-35, DFTT-29-2008",
    doi = "10.1088/1126-6708/2009/03/079",
    journal = "JHEP",
    volume = "03",
    pages = "079",
    year = "2009"
}

@article{Kidonakis:1998nf,
    author = "Kidonakis, Nikolaos and Oderda, Gianluca and Sterman, George F.",
    title = "{Evolution of color exchange in QCD hard scattering}",
    eprint = "hep-ph/9803241",
    archivePrefix = "arXiv",
    reportNumber = "ITP-SB-98-23, EDINBURGH-98-3",
    doi = "10.1016/S0550-3213(98)00441-6",
    journal = "Nucl. Phys. B",
    volume = "531",
    pages = "365--402",
    year = "1998"
}

@article{Kidonakis:1998bk,
    author = "Kidonakis, Nikolaos and Oderda, Gianluca and Sterman, George F.",
    title = "{Threshold resummation for dijet cross-sections}",
    eprint = "hep-ph/9801268",
    archivePrefix = "arXiv",
    reportNumber = "EDINBURGH-97-22, ITP-SB-97-78",
    doi = "10.1016/S0550-3213(98)00243-0",
    journal = "Nucl. Phys. B",
    volume = "525",
    pages = "299--332",
    year = "1998"
}

@article{Aybat:2006wq,
    author = "Aybat, S. Mert and Dixon, Lance J. and Sterman, George F.",
    title = "{The Two-loop anomalous dimension matrix for soft gluon exchange}",
    eprint = "hep-ph/0606254",
    archivePrefix = "arXiv",
    reportNumber = "SLAC-PUB-11907, YITP-SB-06-25",
    doi = "10.1103/PhysRevLett.97.072001",
    journal = "Phys. Rev. Lett.",
    volume = "97",
    pages = "072001",
    year = "2006"
}

@article{Aybat:2006mz,
    author = "Aybat, S. Mert and Dixon, Lance J. and Sterman, George F.",
    title = "{The Two-loop soft anomalous dimension matrix and resummation at next-to-next-to leading pole}",
    eprint = "hep-ph/0607309",
    archivePrefix = "arXiv",
    reportNumber = "YITP-SB-06-28, SLAC-PUB-11969",
    doi = "10.1103/PhysRevD.74.074004",
    journal = "Phys. Rev. D",
    volume = "74",
    pages = "074004",
    year = "2006"
}

@article{Tkachov:1981wb,
    author = "Tkachov, F. V.",
    title = "{A theorem on analytical calculability of 4-loop renormalization group functions}",
    doi = "10.1016/0370-2693(81)90288-4",
    journal = "Phys. Lett. B",
    volume = "100",
    pages = "65--68",
    year = "1981"
}

@article{Chetyrkin:1981qh,
    author = "Chetyrkin, K. G. and Tkachov, F. V.",
    title = "{Integration by parts: The algorithm to calculate $\beta$-functions in 4 loops}",
    doi = "10.1016/0550-3213(81)90199-1",
    journal = "Nucl. Phys. B",
    volume = "192",
    pages = "159--204",
    year = "1981"
}

@article{Laporta:2000dsw,
    author = "Laporta, S.",
    title = "{High-precision calculation of multiloop Feynman integrals by difference equations}",
    eprint = "hep-ph/0102033",
    archivePrefix = "arXiv",
    doi = "10.1142/S0217751X00002159",
    journal = "Int. J. Mod. Phys. A",
    volume = "15",
    pages = "5087--5159",
    year = "2000"
}

@article{Kotikov:1990kg,
    author = "Kotikov, A. V.",
    title = "{Differential equations method: New technique for massive Feynman diagrams calculation}",
    reportNumber = "ITF-90-31E",
    doi = "10.1016/0370-2693(91)90413-K",
    journal = "Phys. Lett. B",
    volume = "254",
    pages = "158--164",
    year = "1991"
}

@article{Remiddi:1997ny,
    author = "Remiddi, Ettore",
    title = "{Differential equations for Feynman graph amplitudes}",
    eprint = "hep-th/9711188",
    archivePrefix = "arXiv",
    reportNumber = "DFUB-97-15, DFUB 97-15",
    doi = "10.1007/BF03185566",
    journal = "Nuovo Cim. A",
    volume = "110",
    pages = "1435--1452",
    year = "1997"
}

@article{Gehrmann:1999as,
    author = "Gehrmann, T. and Remiddi, E.",
    title = "{Differential equations for two-loop four-point functions}",
    eprint = "hep-ph/9912329",
    archivePrefix = "arXiv",
    reportNumber = "TTP-99-49",
    doi = "10.1016/S0550-3213(00)00223-6",
    journal = "Nucl. Phys. B",
    volume = "580",
    pages = "485--518",
    year = "2000"
}

@article{Cutkosky:1960sp,
    author = "Cutkosky, R. E.",
    title = "{Singularities and discontinuities of Feynman amplitudes}",
    doi = "10.1063/1.1703676",
    journal = "J. Math. Phys.",
    volume = "1",
    pages = "429--433",
    year = "1960"
}

@article{Anastasiou:2002yz,
    author = "Anastasiou, Charalampos and Melnikov, Kirill",
    title = "{Higgs boson production at hadron colliders in NNLO QCD}",
    eprint = "hep-ph/0207004",
    archivePrefix = "arXiv",
    reportNumber = "SLAC-PUB-9273",
    doi = "10.1016/S0550-3213(02)00837-4",
    journal = "Nucl. Phys. B",
    volume = "646",
    pages = "220--256",
    year = "2002"
}

@article{Anastasiou:2003yy,
    author = "Anastasiou, Charalampos and Dixon, Lance J. and Melnikov, Kirill and Petriello, Frank",
    title = "{Dilepton rapidity distribution in the Drell-Yan process at NNLO in QCD}",
    eprint = "hep-ph/0306192",
    archivePrefix = "arXiv",
    reportNumber = "SLAC-PUB-10000, UH-511-1029-03",
    doi = "10.1103/PhysRevLett.91.182002",
    journal = "Phys. Rev. Lett.",
    volume = "91",
    pages = "182002",
    year = "2003"
}

@article{Goncharov:2001iea,
    author = "Goncharov, A. B.",
    title = "{Multiple polylogarithms and mixed Tate motives}",
    eprint = "math/0103059",
    archivePrefix = "arXiv",
    month = "3",
    year = "2001"
}

@article{Duhr:2019tlz,
    author = "Duhr, Claude and Dulat, Falko",
    title = "{PolyLogTools {\textemdash} polylogs for the masses}",
    eprint = "1904.07279",
    archivePrefix = "arXiv",
    primaryClass = "hep-th",
    reportNumber = "CP3-19-17, CERN-TH-2019-045, SLAC-PUB-17423",
    doi = "10.1007/JHEP08(2019)135",
    journal = "JHEP",
    volume = "08",
    pages = "135",
    year = "2019"
}

@article{Gao:2023ulg,
    author = "Gao, Mei-Sen and Kang, Zhong-Bo and Shao, Ding Yu and Terry, John and Zhang, Cheng",
    title = "{QCD resummation of dijet azimuthal decorrelations in pp and pA collisions}",
    eprint = "2306.09317",
    archivePrefix = "arXiv",
    primaryClass = "hep-ph",
    reportNumber = "LA-UR-23-24761",
    doi = "10.1007/JHEP10(2023)013",
    journal = "JHEP",
    volume = "10",
    pages = "013",
    year = "2023"
}

@article{huangAMFlow20Significant2026,
  author = {Huang, Rui-Jun and Liu, Xiao and Ma, Yan-Qing},
  title = {{AMFlow 2.0: significant algorithmic and software improvements for Feynman integral evaluation}},
  eprint = {2607.08477},
  archivePrefix = {arXiv},
  primaryClass = {hep-ph},
  year = {2026},
}

@article{liuCalculationFeynmanLoop2021,
  author = {Liu, Xiao and Ma, Yan-Qing and Tao, Wei and Zhang, Peng},
  title = {{Calculation of Feynman loop integration and phase-space integration via auxiliary mass flow}},
  eprint = {2009.07987},
  archivePrefix = {arXiv},
  primaryClass = {hep-ph},
  journal = {Chinese Physics C},
  volume = {45},
  number = {1},
  pages = {013115},
  doi = {10.1088/1674-1137/abc538},
  year = {2021},
}

@article{liuAutomaticComputationFeynman2022,
  author = {Liu, Zhi-Feng and Ma, Yan-Qing},
  title = {{Automatic computation of Feynman integrals containing linear propagators via auxiliary mass flow}},
  eprint = {2201.11636},
  archivePrefix = {arXiv},
  primaryClass = {hep-ph},
  journal = {Physical Review D},
  volume = {105},
  number = {7},
  pages = {074003},
  doi = {10.1103/PhysRevD.105.074003},
  year = {2022},
}

@article{liuDeterminingFeynmanIntegrals2022,
  author = {Liu, Zhi-Feng and Ma, Yan-Qing},
  title = {{Determining Feynman Integrals with Only Input from Linear Algebra}},
  eprint = {2201.11637},
  archivePrefix = {arXiv},
  primaryClass = {hep-ph},
  journal = {Physical Review Letters},
  volume = {129},
  number = {22},
  pages = {222001},
  doi = {10.1103/PhysRevLett.129.222001},
  year = {2022},
}

@article{Liu:2017jxz,
    author = "Liu, Xiao and Ma, Yan-Qing and Wang, Chen-Yu",
    title = "{A Systematic and Efficient Method to Compute Multi-loop Master Integrals}",
    eprint = "1711.09572",
    archivePrefix = "arXiv",
    primaryClass = "hep-ph",
    doi = "10.1016/j.physletb.2018.02.026",
    journal = "Phys. Lett. B",
    volume = "779",
    pages = "353--357",
    year = "2018"
}

@article{Liu:2021wks,
    author = "Liu, Xiao and Ma, Yan-Qing",
    title = "{Multiloop corrections for collider processes using auxiliary mass flow}",
    eprint = "2107.01864",
    archivePrefix = "arXiv",
    primaryClass = "hep-ph",
    doi = "10.1103/PhysRevD.105.L051503",
    journal = "Phys. Rev. D",
    volume = "105",
    number = "5",
    pages = "L051503",
    year = "2022"
}

@article{caolaThreeloopHelicityAmplitudes2021,
    author = "Caola, Fabrizio and Chakraborty, Amlan and Gambuti, Giulio and von Manteuffel, Andreas and Tancredi, Lorenzo",
    title = "{Three-loop helicity amplitudes for four-quark scattering in massless QCD}",
    eprint = "2108.00055",
    archivePrefix = "arXiv",
    primaryClass = "hep-ph",
    reportNumber = "MSUHEP-21-16, OUTP-21-20P",
    doi = "10.1007/JHEP10(2021)206",
    journal = "JHEP",
    volume = "10",
    pages = "206",
    year = "2021"
}

@article{Caola:2021izf,
    author = "Caola, Fabrizio and Chakraborty, Amlan and Gambuti, Giulio and von Manteuffel, Andreas and Tancredi, Lorenzo",
    title = "{Three-Loop Gluon Scattering in QCD and the Gluon Regge Trajectory}",
    eprint = "2112.11097",
    archivePrefix = "arXiv",
    primaryClass = "hep-ph",
    reportNumber = "OUTP-21-28P, MSUHEP-21-035, TUM-HEP-1382/21",
    doi = "10.1103/PhysRevLett.128.212001",
    journal = "Phys. Rev. Lett.",
    volume = "128",
    number = "21",
    pages = "212001",
    year = "2022"
}

@article{Caola:2022dfa,
    author = "Caola, Fabrizio and Chakraborty, Amlan and Gambuti, Giulio and von Manteuffel, Andreas and Tancredi, Lorenzo",
    title = "{Three-loop helicity amplitudes for quark-gluon scattering in QCD}",
    eprint = "2207.03503",
    archivePrefix = "arXiv",
    primaryClass = "hep-ph",
    reportNumber = "OUTP-22-09P, MSUHEP-22-023, TUM-HEP-1404/22",
    doi = "10.1007/JHEP12(2022)082",
    journal = "JHEP",
    volume = "12",
    pages = "082",
    year = "2022"
}

@article{Ebert:2020yqt,
    author = "Ebert, Markus A. and Mistlberger, Bernhard and Vita, Gherardo",
    title = "{Transverse momentum dependent PDFs at N$^3$LO}",
    eprint = "2006.05329",
    archivePrefix = "arXiv",
    primaryClass = "hep-ph",
    reportNumber = "MIT-CTP/5209, SLAC-PUB-17535",
    doi = "10.1007/JHEP09(2020)146",
    journal = "JHEP",
    volume = "09",
    pages = "146",
    year = "2020"
}

@article{luoUnpolarizedQuarkGluon2021,
    author = "Luo, Ming-xing and Yang, Tong-Zhi and Zhu, Hua Xing and Zhu, Yu Jiao",
    title = "{Unpolarized quark and gluon TMD PDFs and FFs at N$^{3}$LO}",
    eprint = "2012.03256",
    archivePrefix = "arXiv",
    primaryClass = "hep-ph",
    doi = "10.1007/JHEP06(2021)115",
    journal = "JHEP",
    volume = "06",
    pages = "115",
    year = "2021"
}

@article{Korchemsky:1987wg,
    author = "Korchemsky, G. P. and Radyushkin, A. V.",
    title = "{Renormalization of the Wilson Loops Beyond the Leading Order}",
    doi = "10.1016/0550-3213(87)90277-X",
    journal = "Nucl. Phys. B",
    volume = "283",
    pages = "342--364",
    year = "1987"
}

@article{Moch:2004pa,
    author = "Moch, S. and Vermaseren, J. A. M. and Vogt, A.",
    title = "{The Three loop splitting functions in QCD: The Nonsinglet case}",
    eprint = "hep-ph/0403192",
    archivePrefix = "arXiv",
    reportNumber = "DESY-04-047, SFB-CPP-04-09, NIKHEF-04-001",
    doi = "10.1016/j.nuclphysb.2004.03.030",
    journal = "Nucl. Phys. B",
    volume = "688",
    pages = "101--134",
    year = "2004"
}

@article{Li:2014afw,
    author = "Li, Ye and von Manteuffel, Andreas and Schabinger, Robert M. and Zhu, Hua Xing",
    title = "{Soft-virtual corrections to Higgs production at N$^3$LO}",
    eprint = "1412.2771",
    archivePrefix = "arXiv",
    primaryClass = "hep-ph",
    reportNumber = "SLAC-PUB-16169, MITP-14-095",
    doi = "10.1103/PhysRevD.91.036008",
    journal = "Phys. Rev. D",
    volume = "91",
    pages = "036008",
    year = "2015"
}

@article{Dong:2026eas,
    author = "Dong, Liang and Fang, Shen and Gao, Jun and Li, Hai Tao and Shao, Ding Yu and Zhu, Yu Jiao",
    title = "{Next-to-Next-to-Leading-Order QCD Corrections to Hadron Production in Deep-Inelastic Scattering at Finite Transverse Momentum}",
    eprint = "2602.22972",
    archivePrefix = "arXiv",
    primaryClass = "hep-ph",
    doi = "10.1103/bf1g-9hq7",
    journal = "Phys. Rev. Lett.",
    volume = "137",
    number = "8",
    pages = "081902",
    year = "2026"
}

@article{Dong:2026uvw,
    author = "Dong, Liang and Fang, Shen and Gao, Jun and Li, Hai Tao and Shao, Ding Yu and Zhu, Hua Xing and Zhu, Yu Jiao",
    title = "{Two-Dimensional Transverse-Momentum Subtraction and Semi-Inclusive Deep-Inelastic Scattering at Next-to-Next-to-Next-to-Leading Order in QCD}",
    eprint = "2603.29673",
    archivePrefix = "arXiv",
    primaryClass = "hep-ph",
    doi = "10.1103/gnk4-8p43",
    journal = "Phys. Rev. Lett.",
    volume = "137",
    number = "15",
    pages = "151901",
    year = "2026"
}

@article{Dong:2026eho,
    author = "Dong, Liang and Fang, Shen and Gao, Jun and Li, Hai Tao and Shao, Ding Yu and Zhou, Bin and Zhu, Yu Jiao",
    title = "{Polarized Semi-Inclusive Deep-Inelastic Scattering at $\mathcal O(\alpha_s^3)$ in QCD}",
    eprint = "2609.13743",
    archivePrefix = "arXiv",
    primaryClass = "hep-ph",
    month = "9",
    year = "2026"
}

@article{Buonocore:2026yai,
    author = "Buonocore, Luca and Delto, Maximilian and Melnikov, Kirill and Monni, Pier Francesco and Pikelner, Andrey and Vita, Gherardo",
    title = "{N-Jettiness soft functions made simple}",
    eprint = "2604.13167",
    archivePrefix = "arXiv",
    primaryClass = "hep-ph",
    reportNumber = "TTP26-012, P3H-26-027, CERN-TH-2026-055",
    doi = "10.1007/JHEP08(2026)158",
    journal = "JHEP",
    volume = "08",
    pages = "158",
    year = "2026"
}

@article{Agarwal:2026dnj,
    author = "Agarwal, Prem and Melnikov, Kirill and Pedron, Ivan and Pikelner, Andrey",
    title = "{NNLO $N$-jettiness soft function for processes with massless and massive partons}",
    eprint = "2610.06040",
    archivePrefix = "arXiv",
    primaryClass = "hep-ph",
    reportNumber = "TTP26-036, P3H-26-077",
    month = "10",
    year = "2026"
}

@article{Baranowski:2024vxg,
    author = "Baranowski, Daniel and Delto, Maximilian and Melnikov, Kirill and Pikelner, Andrey and Wang, Chen-Yu",
    title = "{Zero-Jettiness Soft Function to Third Order in Perturbative QCD}",
    eprint = "2409.11042",
    archivePrefix = "arXiv",
    primaryClass = "hep-ph",
    reportNumber = "TTP24-033,P3H-24-061,TUM-HEP-1526/24,MPP-2024-179,ZU-TH 45/24",
    doi = "10.1103/PhysRevLett.134.191902",
    journal = "Phys. Rev. Lett.",
    volume = "134",
    number = "19",
    pages = "191902",
    year = "2025"
}

@article{Buonocore:2026tsu,
    author = "Buonocore, Luca and Delto, Maximilian and Melnikov, Kirill and Monni, Pier Francesco and Pikelner, Andrey and Vita, Gherardo",
    title = "{N$^3$LO $0$-Jettiness soft function with NLO subtractions}",
    eprint = "2612.13692",
    archivePrefix = "arXiv",
    primaryClass = "hep-ph",
    reportNumber = "TTP26-046, P3H-26-101, CERN-TH-2026-222",
    month = "12",
    year = "2026"
}

@article{Buonocore:2026eav,
    author = "Buonocore, Luca and Delto, Maximilian and Melnikov, Kirill and Monni, Pier Francesco and Pikelner, Andrey and Vita, Gherardo",
    title = "{$N$-jettiness soft functions at N$^3$LO: the dipole contributions}",
    eprint = "2612.22928",
    archivePrefix = "arXiv",
    primaryClass = "hep-ph",
    reportNumber = "TTP26-049, P3H-26-106, CERN-TH-2026-339",
    month = "12",
    year = "2026"
}

@article{Buonocore:2025ysd,
    author = {Buonocore, Luca and Grazzini, Massimiliano and Guadagni, Flavio and Haag, J{\"u}rg and Rottoli, Luca},
    title = "{The quark jet function for $k_T$-like variables in NNLO QCD}",
    eprint = "2508.19226",
    archivePrefix = "arXiv",
    primaryClass = "hep-ph",
    reportNumber = "ZU-TH 54/25, CERN-TH-2025-167",
    doi = "10.1140/epjc/s10052-025-15048-2",
    journal = "Eur. Phys. J. C",
    volume = "85",
    number = "11",
    pages = "1290",
    year = "2025"
}

@article{Buonocore:2025ucn,
    author = {Buonocore, Luca and Grazzini, Massimiliano and Guadagni, Flavio and Haag, J{\"u}rg and Kallweit, Stefan and Rottoli, Luca},
    title = "{Jet production at NNLO: exploring a new scheme}",
    eprint = "2512.03954",
    archivePrefix = "arXiv",
    primaryClass = "hep-ph",
    reportNumber = "ZU-TH 83/25, CERN-TH-2025-232",
    doi = "10.1007/JHEP04(2026)023",
    journal = "JHEP",
    volume = "04",
    pages = "023",
    year = "2026"
}

\end{document}